\documentclass[aps,prd,twocolumn,prd,showpacs,showkeys,preprintnumbers,bibnotes,floatfix,longbibliography,notitlepage,nofootinbib,superscriptaddress,superscriptgaddress,
]{revtex4-2}

\pdfoutput=1
\usepackage{amsmath}
\usepackage{amsfonts}
\usepackage{amssymb}
\usepackage{mathrsfs}
\usepackage{graphicx}
\usepackage{color}
\usepackage{bbding}
\usepackage{tabularx}
\usepackage[usenames,dvipsnames,table]{xcolor}
\usepackage[normalem]{ulem}
\usepackage{makecell}
\usepackage{slashed}
\usepackage{bm}
\usepackage{booktabs}
\usepackage{cancel}

\usepackage[hidelinks]{hyperref}
\usepackage{multirow}
\usepackage{makecell}
\usepackage{upgreek}
\usepackage[capitalise]{cleveref}

\begin{document}

\title{Distinct signatures of axion-like particles at neutrino experiments}
% \title{Probing Electron--Muon Flavor-Violating ALPs with Atmospheric Muons in Liquid-Argon TPCs}

\author{Zuowei Liu}
\email{zuoweiliu@nju.edu.cn}
% \thanks{Corresponding author.\\ zuoweiliu@nju.edu.cn}
\affiliation{Department of Physics, Nanjing University, Nanjing 210093, China}

\author{Jindong Lyu}
\email{602024220054@smail.nju.edu.cn}
\affiliation{Department of Physics, Nanjing University, Nanjing 210093, China}

\author{Ningqiang Song}
\email{songnq@itp.ac.cn}
\affiliation{Institute of Theoretical Physics, Chinese Academy of Sciences, Beijing, 100190, China}

\date{\today}

\begin{abstract}

We demonstrate that large-scale neutrino experiments, in particular liquid-argon time projection chambers (LArTPCs) can be repurposed for searches for new physics beyond the Standard Model. With flavor-violating interactions, axion-like particles (ALPs) can be resonantly produced when muons from the atmosphere collide with electrons in LArTPCs, which produce distinct displaced-vertex-like signatures. We present a comprehensive calculation of the cross section including the tree-level coalescence process, the soft-plus-virtual correction and the radiative hard photon emission above the detection threshold. We find that the existing ICARUS data can already probe the ALP coupling more than one order of magnitude below the existing constraints for ALPs heavier than muon. Although the sensitivity from DUNE is suppressed due to overburden, a DUNE-size experiment operating near the surface will significantly improve the sensitivity to ALPs.

\end{abstract}

\maketitle
%\tableofcontents

\section{Introduction}\label{sec:introduction}

Light pseudoscalar particles are naturally realized as pseudo-Nambu--Goldstone bosons (pNGBs) of spontaneously broken approximate global symmetries. The best-known example is the QCD axion, introduced through the Peccei--Quinn solution as a dynamical solution to the strong CP problem \cite{Peccei:1977hh,Wilczek:1977pj,Weinberg:1977ma,Kuster:2008zz,DiLuzio:2020wdo}. Closely related pNGBs arise from spontaneously broken lepton-number and family symmetries, giving rise to majorons, familons, and flavored axions \cite{Gelmini:1980re,Davidson:1981zd,Wilczek:1982rv}. More generally, axion-like particles (ALPs) need not obey the QCD-axion mass--coupling relation and can emerge in a broad range of ultraviolet constructions, including string-theoretic realizations \cite{Svrcek:2006yi,Arvanitaki:2009fg}.

The interactions of such particles need not be flavor diagonal. In particular, when the charges associated with the broken symmetry are flavor dependent and misaligned with the Standard Model Yukawa matrices, rotation to the fermion mass basis generically induces flavor-off-diagonal couplings to charged leptons \cite{Davidson:1981zd,Wilczek:1982rv,Ema:2016ops,Calibbi:2016hwq,Bjorkeroth:2018dzu}. At the effective-field-theory level, renormalization-group evolution and low-energy matching can further alter the flavor structure and generate additional effective couplings \cite{Choi:2017gpf,Chala:2020wvs,Bauer:2020jbp}. These flavor-violating interactions are constrained by rare charged-lepton decays and accelerator searches \cite{Ziegler:2026kis,Endo:2020mev,Davoudiasl:2021haa,Cheung:2021mol,Davoudiasl:2021mjy,Araki:2022xqp,Calibbi:2022izs,Batell:2024cdl,Calibbi:2024rcm,Derenzo:1969za,Jodidio:1986mz,Bryman:1986wn,Bilger:1998rp,TWIST:2014ymv,PIENU:2020loi,Calibbi:2020jvd,Jho:2022snj,Knapen:2023zgi,Knapen:2024fvh}, as well as by indirect probes such as muonium--antimuonium conversion \cite{Bauer:2019gfk,Cornella:2019uxs,Bauer:2021mvw,Willmann:1998gd} and astrophysical observations of neutron stars and supernovae \cite{Calibbi:2020jvd,Zhang:2023vva,Li:2025beu,Huang:2025rmy,Huang:2025xvo}. For ALPs heavier than the muon, however, the stringent constraints from muon decay become kinematically inaccessible, leaving this mass region comparatively weakly constrained.

On the other hand, liquid-argon time projection chambers (LArTPCs) are frequently employed in accelerator neutrino experiments, such as ICARUS, ArgoNeuT, MicroBooNE, SBND and DUNE. They have been successful in measuring the neutrino interaction cross section and examining the anomalies in neutrino oscillation. Furthermore, DUNE will offer precise measurement of neutrino oscillation parameters, CP violation and mass ordering.

\begin{figure}[t]
    \centering
    \includegraphics[width=0.48\textwidth]{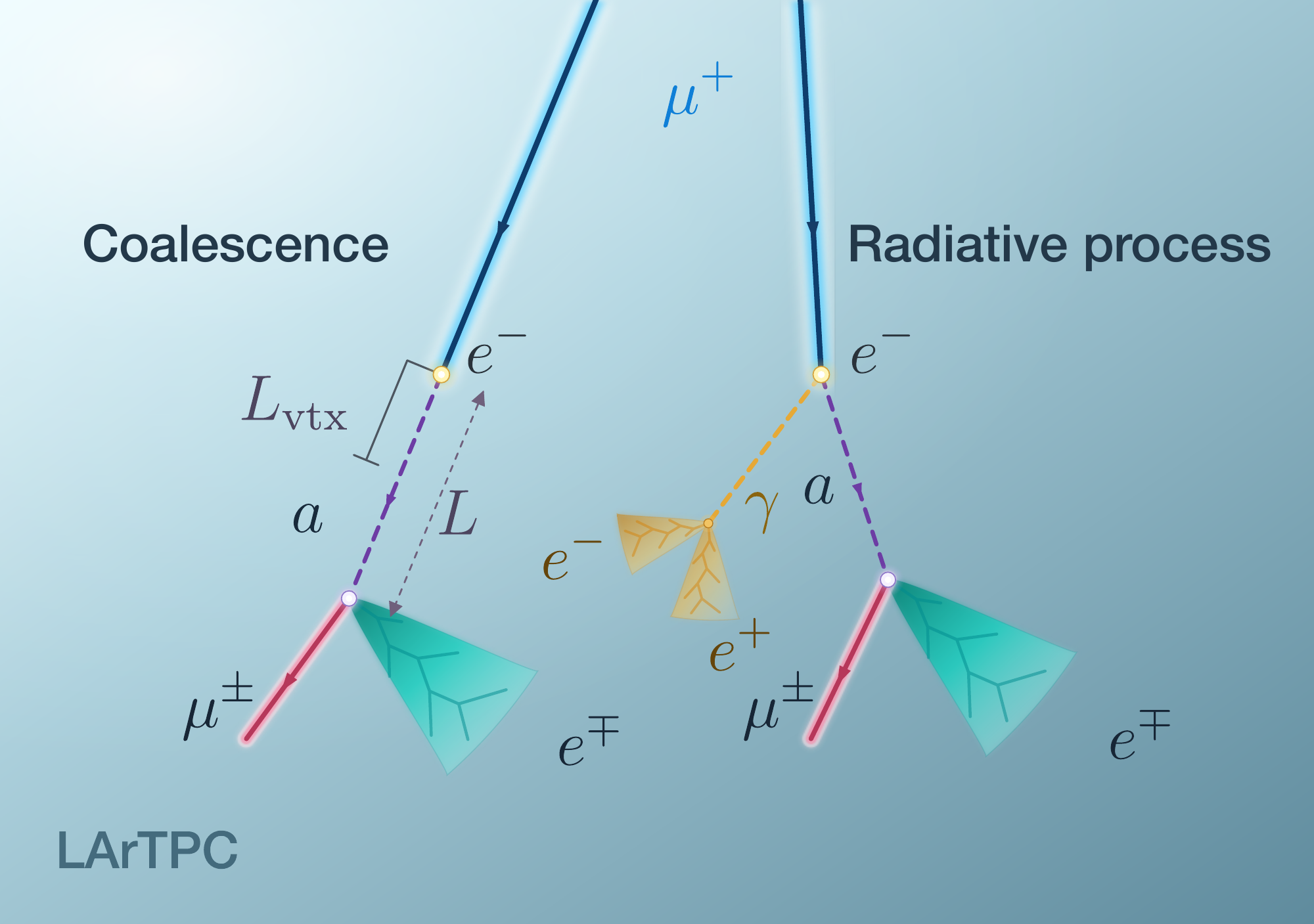}
    \caption{Topologies of ALP production and decay in a LArTPC. An atmospheric $\mu^+$ interacts with an electron to produce an ALP resonantly through the coalescence process (left) or radiative photon emission (right). The ALP subsequently decays through $a\to e^\mp\mu^\pm$. The processes are expected to be background-free if the ALP decay length exceeds the vertex reconstruction resolution in the detector.}
    \label{fig:LArTPC_signal_schematic}
\end{figure}

In this work, we demonstrate that large-scale neutrino experiments, in particular LArTPC experiments can be repurposed as economical large muon ``colliders''. The atmospheric muons serve as a natural muon beam, which collide with the target in LArTPC and scan different center of mass energies in searches for physics beyond the Standard Model (SM). We propose to study ALPs in such colliders---a positively charged atmospheric muon traversing the detector can interact with an atomic electron and produce a heavy ALP resonantly either through the coalescence process $e^-\mu^+\to a$ or through radiative photon production $e^-\mu^+\to a\gamma$, assuming flavor-violating ALP interactions.  
The resulting detector-level topologies are illustrated in Fig.~\ref{fig:LArTPC_signal_schematic}. In both production channels, the ALP may propagate away from the primary interaction point before decaying through $a\to e^\mp\mu^\pm$, while the radiative channel additionally contains a photon emitted from the primary vertex.

LArTPC experiments are well suited to this search because they combine sizable target masses with relatively low electromagnetic thresholds and high-resolution imaging. If the decay length of ALP exceeds the vertex resolution at LArTPC, the event is expected to be free from irreducible SM background. 
We take ICARUS and DUNE as examples, and calculate the ALP production rate consistently from the tree-level coalescence process, the soft and virtual corrections to the coalescence process, and the hard photon emission above the detection threshold.

We find that the ICARUS data can already probe ALP couplings more than one order of magnitude below the existing constraint, and the projected $10$-yr data will provide additional improvement. While the DUNE far detector is not as competitive due to the reduced muon flux deep underground, a DUNE-size LArTPC detector operating near the surface will offer superior sensitivities to ALP couplings.

The remainder of this paper is organized as follows. In Sec.~\ref{sec:ALP_model} we introduce the lepton-flavor-violating (LFV) ALP interactions. In Sec.~\ref{sec:prod xsecs} we compute the production cross section of ALP. We calculate the event rate at neutrino experiments in  Sec.~\ref{sec:lartpc_event_rate} and present the sensitivities in Sec.~\ref{sec:projected_sensitivities}. We then discuss the event topologies and possible background in Sec.~\ref{sec:topology}.
Finally, we conclude in Sec.~\ref{sec:conclusion}.

\section{Flavor-violating ALP interactions}\label{sec:ALP_model}

We consider an ALP interaction that violates electron and muon flavor numbers. At leading order in the derivative expansion, the relevant interaction can be written as~\cite{Calibbi:2024rcm,Bauer:2019gfk}
\begin{equation}\label{eq:Lagrangian_density}
    \mathcal{L}_{\mathrm{int}} = \frac{\partial_{\mu}a}{2f_a} \bar{\mu}\gamma^\mu \left(C_{e\mu}^{V}+C_{e\mu}^{A}\gamma_5\right)e +\mathrm{h.c.},
\end{equation}
where $a$ is the ALP field, $f_a$ is the ALP decay constant, and $C_{e\mu}^{V,A}$ are dimensionless flavor-violating vector and axial couplings. 
The Hermitian-conjugate term describes the corresponding charge-conjugate interaction. 
We have set the flavor-conserving axial current to be zero, and will discuss its effect in Sec.~\ref{sec:topology}. 
Using the equations of motion for on-shell external leptons, the derivative interaction is equivalent at the amplitude level to the following non-derivative dimension-four form~\cite{Calibbi:2024rcm}
\begin{equation}\label{eq:Lagrangian_density_rewrite}
    \mathcal{L}_{\mathrm{int}} = -ia\bar{\mu} \left( g_{ae\mu}^{V} +g_{ae\mu}^{A}\gamma_5 \right)e +\mathrm{h.c.}, 
\end{equation}
with
\begin{equation}
    \label{eq:gVgA_definition}
    g_{ae\mu}^{V} \equiv \frac{C_{e\mu}^{V}(m_\mu-m_e)}{2f_a}, \qquad
    g_{ae\mu}^{A} \equiv \frac{C_{e\mu}^{A}(m_\mu+m_e)}{2f_a}.
\end{equation}

\section{ALP production cross sections}\label{sec:prod xsecs}
\begin{figure}[t]
    \centering
    \includegraphics[width=0.49\textwidth]{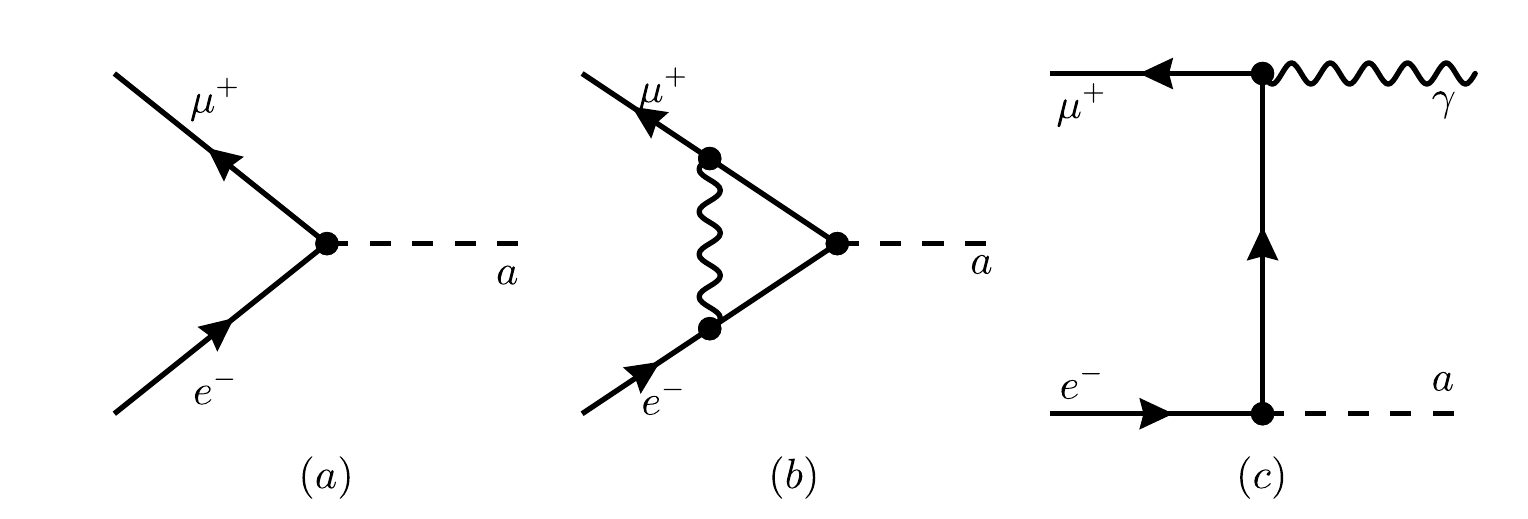}
    \caption{Feynman diagrams for ALP production: (a) tree-level coalescence, $\mu^+e^-\to a$; (b) the one-loop QED vertex correction to the coalescence amplitude; and (c) radiative process, $\mu^+e^-\to a\gamma$, with photon emission from the muon or electron. 
    }
    \label{fig:production_feynman_diagrams}
\end{figure}
We now turn to the cosmic-ray muon interaction cross sections for ALP production at neutrino experiments. As illustrated in Fig.~\ref{fig:production_feynman_diagrams}, up to the linear order in the fine structure constant $\alpha$, the LFV interaction in Eq.~\eqref{eq:Lagrangian_density_rewrite} gives rise to two production channels with distinct kinematics and detection signatures: muon-electron coalescence 
\begin{equation}\label{eq:coal_process}
    \mu^+(k_\mu)+e^-(k_e)\to a(k_a)\,,
\end{equation}
and radiative photon emission
\begin{equation}\label{eq:radiative_process}
    \mu^+(k_\mu)+e^-(k_e)\to a(k_a)+\gamma(q)\,,
\end{equation}
where $k_\mu$, $k_e$, $k_a$ and $q$ are the four-momenta of the initial- and final-state particles. For the latter process, the photon can be radiated either from the muon or the electron.  As the cosmic-ray muon energy is much higher than the binding energy of atomic electrons, we assume that the electrons are at rest in the scattering. The Mandelstam variable is given by
\begin{equation}\label{eq:fixed_target_s}
    s=(k_e+k_\mu)^2=m_e^2+m_\mu^2+2m_eE_\mu, 
\end{equation}
where $E_\mu$ is the incident muon energy in the lab frame.

For the coalescence process, one has $s=m_a^2$, which indicates that the condition
\begin{equation}\label{eq:Emu_star}
    E_\mu=E_\mu^\star \equiv \frac{m_a^2-m_\mu^2-m_e^2}{2m_e}
\end{equation}
must be satisfied for on-shell ALP production. There is a one-to-one correspondence between the ALP mass and the muon energy, and the ALP mass 
% will select the
selects a specific energy in the cosmic-ray muon spectrum.
Note that the requirement $E_\mu^\star \geq m_\mu$ is equivalent to $m_a \geq m_\mu + m_e$, which places a minimum limit on the mass of ALP that can be produced physically 
%in the muon scattering process.
in the coalescence process.

For the radiative production process, as a consequence of photon emission, 
we instead have 
% $E_\mu>E_\mu^\star$. 
$E_\mu>E_\mu^\star$.
Depending on whether or not the final-state photon can be resolved in the detector, the scattering cross section is also different. We now discuss the cross sections in three different cases: muon-electron coalescence, photon emission below the detection threshold, and photon emission above the detection threshold. Hereafter we refer to photons with energy above (below) the detection threshold 
as hard (soft) photons.

\subsection{Tree-level muon-electron coalescence}\label{sec:subsec_coalescence}

For the tree-level muon-electron coalescence process, $\mu^+ e^- \to a$, the spin-averaged squared matrix element for the general interaction in Eq.~{\eqref{eq:Lagrangian_density_rewrite}} is
\begin{equation}\label{eq:Mcoal_squared_general_on_shell}
        \overline{|\mathcal{M}^{(0)}_{\rm coal}|^2} =\ \frac{1}{2}{g_{ae\mu}}^2 \left[ m_a^2-(m_\mu\mp m_e)^2 \right]\,,
\end{equation}
assuming only one type of coupling is present, where the minus (plus) sign is taken for $g_{ae\mu}=g_{ae\mu}^A(g_{ae\mu}^V)$. For simplicity, we have taken $g_{ae\mu}$ to be real and positive in the analysis. A complex $g_{ae\mu}$ will only manifest as $\left|g_{ae\mu}\right|$ in the results.
This gives the tree-level coalescence cross section
\begin{equation}
\label{eq:sigma_coal_main}
    \sigma_{\rm coal}^{(0)} =\dfrac{\pi g_{ae\mu}^2}{4m_e}\ \frac{1-(x\mp y)^2}{\sqrt{\lambda(1,x^2,y^2)}}  
    \delta(E_\mu-E_\mu^\star),
\end{equation}
where we have defined $x\equiv m_\mu/m_a$ and $y\equiv m_e/m_a$, and the K\"all\'en function 
\begin{equation}\label{eq:kallen_function}
    \lambda(a,b,c) = a^2 + b^2 + c^2 - 2ab - 2ac - 2bc\,.
\end{equation}
As expected, the cross section sharply peaks at $E_\mu=E_\mu^\star$, and the delta function will be convolved with the cosmic-ray muon spectrum. 

\subsection{Radiative soft photon emission and virtual correction}

The coalescence process may also be associated with the initial-state radiation (ISR).
In the regime where the emitted photon is soft enough to be below the detection threshold, 
it cannot be reconstructed, and the event topology looks the same as that of the coalescence process without photon emission.
The corresponding cross section cannot be defined by integrating the tree-level radiative cross section down to zero photon energy, as the contribution from real photon emission is infrared divergent in the soft limit. To regulate it, we assign a small mass $\lambda_{\rm IR}$ to the photon. 
Using the soft-photon approximation, the cross section 
is related to the tree-level coalescence cross section by
\begin{equation}\label{eq:deltaR_soft}
    \dfrac{\sigma_{\rm s}}{\sigma_{\rm coal}^{(0)}}=\frac{\alpha}{\pi} \left[ B(\beta_{e\mu}) \ln\frac{2E_\gamma^{\rm th}}{\lambda_{\rm IR}} + C_{\rm real}^{\rm finite}\right],
\end{equation}
evaluated at the coalescence condition $E_\mu=E_\mu^\star$. A detailed derivation is presented in Appendix~\ref{sec:app_coalescence}. We have defined
\begin{equation}\label{eq:Bbeta_definition}
    B(\beta_{e\mu}) = \frac{1}{\beta_{e\mu}} \ln\frac{1+\beta_{e\mu}}{1-\beta_{e\mu}} -2\,,
\end{equation}
where $\beta_{e\mu}=|\mathbf{k}_\mu|/E_\mu$ is the relative velocity between muon and electron in the lab frame.
The first term 
in Eq.~\eqref{eq:deltaR_soft}
contains the universal soft logarithm, and the second term is the finite contribution from real soft photon emission. It can be readily seen that $\sigma_s\rightarrow \infty$ as $\lambda_{\rm IR}\rightarrow 0$.

The divergence is canceled when we consider the contribution from the virtual photon loop correction of the tree-level coalescence process, i.e., the diagram in Fig.~\ref{fig:production_feynman_diagrams}(b). After subtracting the ultraviolet divergence in the $\overline{\rm MS}$ scheme, the virtual correction to the tree-level coalescence cross section, obtained  from the interference of the leading-order and next-to-leading-order diagrams is
\begin{equation}\label{eq:deltaV_ren}
    \dfrac{\sigma_{\rm v}}{\sigma_{\rm coal}^{(0)}}=\frac{\alpha}{\pi} \left[ B(\beta_{e\mu}) \ln\frac{\lambda_{\rm IR}}{\sqrt{s}} + C_{\rm v}^{\rm finite,\overline{\rm MS}}
\right]\,.
\end{equation}
We derive the form of $C_{\rm v}^{\rm finite,\overline{\rm MS}}$ in Appendix~\ref{sec:app_coalescence} with axial-vector interactions.

The combined contribution to the coalescence cross section $\sigma_{\rm sv}=\sigma_{\rm s}+\sigma_{\rm v}$ in this regime is therefore the sum of the soft photon emission and the virtual correction,
which is independent of $\lambda_{\rm IR}$ and the infrared divergence is canceled, as detailed in Appendix~\ref{sec:app_coalescence}. Numerically, we find that $\sigma_{\rm sv}/\sigma_{\rm coal}^{(0)}$ turns negative at ALP mass $m_a\gtrsim $ 245~MeV, which indicates a suppression of the tree-level coalescence cross section. The combined cross section including corrections $\sigma_{\rm coal}^{(0)}+\sigma_{\rm sv}$ remains positive.

\subsection{Radiative hard photon emission above threshold}\label{sec:subsec_radiative}

Now we consider ISR with hard photon emission.
The corresponding differential cross section is
\begin{equation}\label{eq:diff_xsec_rad}
    \frac{d\sigma_{\rm rad}}{dt}  = \frac{\overline{|\mathcal{M}_{\rm rad}|^2}} {16\pi \lambda(s,m_\mu^2,m_e^2)}\,, 
\end{equation}
where $t\equiv (k_e-k_a)^2=(k_\mu-q)^2$. 
Neglecting $m_e$ only in the  final form of the matrix element, the spin-averaged squared matrix element for 2-to-2 scattering is
\begin{equation}
\begin{aligned}
    \overline{|\mathcal{M}_{\rm rad}|^2} = -4\pi\alpha g_{ae\mu}^2 \left[ \frac{(\tilde{s} + \Delta)^2 + \Delta^2}{\tilde{t}(\tilde{s} + \tilde{t})} + \frac{2\Delta m_\mu^2}{\tilde{t}^2} \right],
\end{aligned}
\label{eq:Mradsimp}
\end{equation}
where $\tilde{t}=t-m_\mu^2$, $\tilde{s}=s-m_a^2$, and $\Delta=m_a^2-m_\mu^2$. 
The full expression for $\overline{|\mathcal{M}_{\rm rad}|^2}$ is detailed in Appendix~\ref{sec:app_amplitude}, 
which is employed,  
together with the full kinematics, to obtain the numerical results.

If the ISR photon is hard enough, this turns into a normal 2-to-2 scattering.
As mentioned earlier, for hard photon emission, we require the photon energy to be higher than the detection threshold $E_\gamma^{\rm th}$. The total cross section is
\begin{equation}\label{eq:sigma_detectable}
    \sigma_{\rm h} = \int_{t_-}^{t_+}dt\, \frac{d\sigma_{\rm rad}}{dt} \Theta\!\left(E_\gamma^{\rm lab}(t)-E_\gamma^{\rm th}\right).
\end{equation}
Here $t_\pm$ denote the physical kinematic limits,
\begin{equation}\label{eq:t_pm_expression}
    t_{\pm} = - \frac{\widetilde{s}}{2s} \left( s+m_\mu^2-m_e^2 \mp \sqrt{\lambda(s,m_\mu^2,m_e^2)} \right)+m_\mu^2\,,
\end{equation}
and $E_{\gamma}^{\rm lab}(t)=(\tilde{s}+\tilde{t})/(2m_e)$ is the photon energy in the lab frame.

\section{Event rate at neutrino experiments}\label{sec:lartpc_event_rate}

We now examine the event rate at neutrino experiments. We will focus on ICARUS and DUNE, two Liquid Argon Time Projection Chamber (LArTPC) experiments with exceptional particle identification and event reconstruction capabilities, which are essential for ALP searches.

\textbf{ICARUS:} ICARUS-T600 is a large-scale operating LArTPC at the Fermilab Short-Baseline Neutrino Program. It has a total active mass of 476 tons of ultra-pure liquid argon, shielded with 3 meters of concrete, and covered with an all-angle cosmic-ray tagger system to identify incoming charged particles~\cite{ArteroPons:2025atg}. The detector records a three-dimensional image of each event. Muons will leave tracks in the detector, and the detection threshold is about 70~MeV~\cite{ICARUS:2025kai}. Using the ionization charge deposited per unit length, it provides excellent electron–photon discrimination~\cite{ICARUS:2023gpo} and reconstructs interaction vertices with millimeter-scale spatial resolution~\cite{ArteroPons:2025atg,ICARUS:2004wqc}. Motivated by the analysis of electromagnetic shower at ICARUS~\cite{ICARUS:2008rwn}, we adopt a photon reconstruction threshold of $50~\mathrm{MeV}$. ICARUS was fully commissioned at Fermilab in 2022 and subsequently completed four physics data-taking periods through July 2025 \cite{osti_2569950}. The combined calendar duration is approximately $1.5$ yr. 

\textbf{DUNE:} The DUNE far detector is a modular LArTPC located at the Sanford Underground Research Facility, about $1.5~{\rm km}$ underground and $1300~{\rm km}$ from Fermilab~\cite{DUNE:2020txw}. The far-detector has sub-centimeter spatial resolution for event imaging, supplemented by a photon-detection system~\cite{DUNE:2020txw}, and is designed with a fiducial mass of 40 kton. We take the vertex resolution of 1 cm. The detection threshold for muon kinetic energy is 30~MeV~\cite{DUNE:2020txw}. It is also sensitive to low energy neutrinos down to about 5 MeV by reconstructing the electromagnetic final states. We therefore take the photon reconstruction threshold of 5 MeV~\cite{DUNE:2020zfm,Brizzolari:2024pwy}. The DUNE far detector is expected to be deployed starting in 2026~\cite{dawson2025dune}.

For a given production process $i$, the ALP production rate is
\begin{equation}\label{eq:event_rate_general}
    \mathcal{R}_i = N_e \int dE_\mu\, \Phi_{\mu^+}(E_\mu)\, \sigma_i(E_\mu,m_a,g_{ae\mu}) ,
\end{equation}
where $N_e$ is the number of target electrons in the detector, and $\sigma_i$ denotes the corresponding production cross section. The final production rate is obtained by adding the tree-level coalescence contribution,
the soft-plus-virtual correction, and the detectable-photon contribution,
\begin{equation}\label{eq:total_rate_definition}
    \mathcal{R}_{\rm total} = \mathcal{R}_{\rm coal}^{(0)} + \mathcal{R}_{\rm sv} + \mathcal{R}_{\rm h}.
\end{equation}

For each detector benchmark, we characterize the incident positive-muon population by the angle-integrated differential flux
\begin{equation}\label{eq:angle_integrated_flux}
    \Phi_{\mu^+}(E_\mu) \equiv \int d\Omega\, \frac{d^2\Phi_{\mu^+}}{dE_\mu d\Omega},
\end{equation}
where $\Omega$ denotes the angular range included in the flux calculation. We calculate charge-resolved atmospheric-muon spectra at the ICARUS and DUNE locations using \texttt{MCEq}~\cite{Fedynitch:2015zbe}, and retain the positive-muon component directly. For ICARUS, we use the corresponding site-specific surface $\mu^+$ spectra penetrating 3 meters of concrete. In contrast, the DUNE-location surface $\mu^+$ spectrum is propagated through a representative depth of $1500\,{\rm m}$ of standard rock using \texttt{MUTE v3}~\cite{Woodley:2024eln}. A comparison of the muon fluxes is shown in Fig.~\ref{fig:muplus_flux_comparison} in Appendix~\ref{sec:app_muplus_flux}.

\begin{figure}[!htb]
    \centering
    \includegraphics[width=0.48\textwidth]{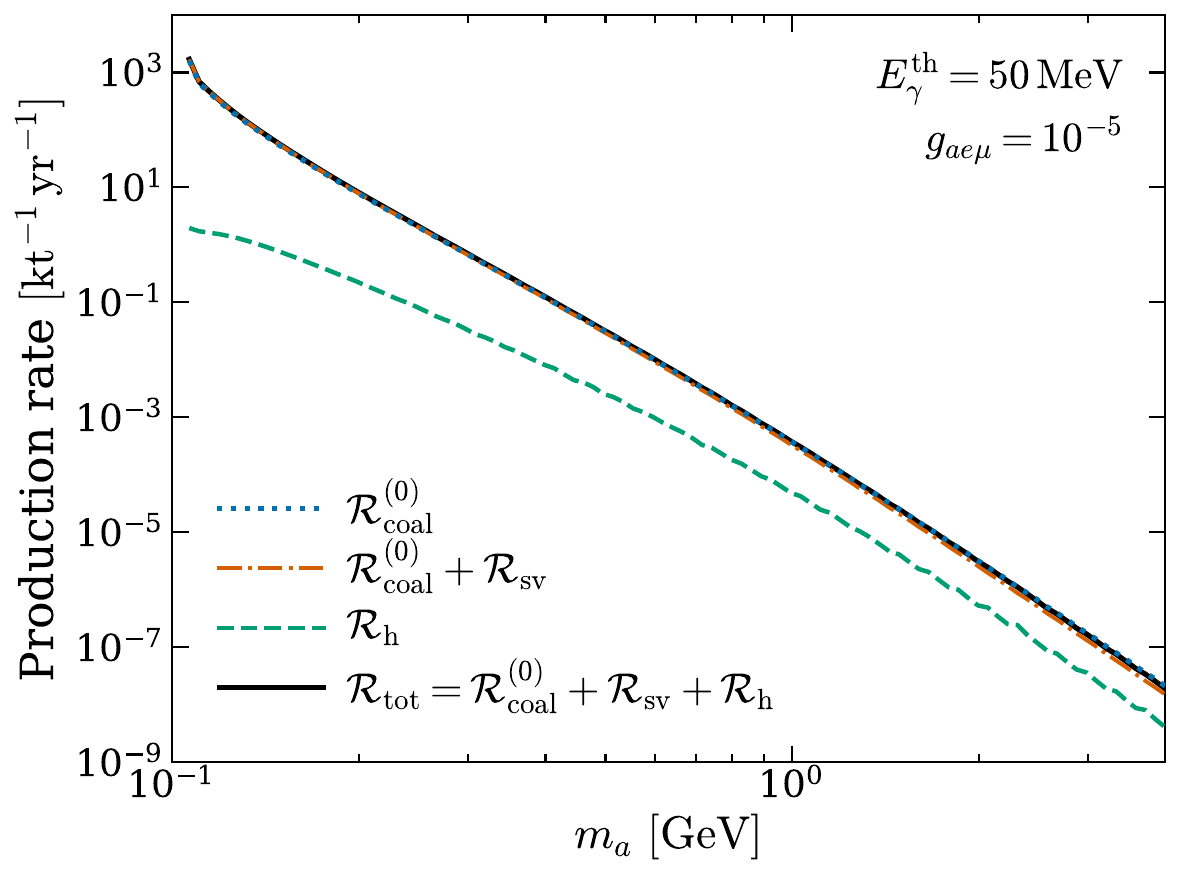}
    \caption{The production rate of ALPs at the ICARUS site. The dotted, dash-dotted, and dashed lines show the tree-level coalescence contribution $\mathcal{R}_{\rm coal}^{(0)}$, the tree-level coalescence with finite soft-plus-virtual correction $\mathcal{R}_{\rm coal}^{(0)}+\mathcal{R}_{\rm sv}$, and the detectable hard photon contribution $\mathcal{R}_{\rm h}$, respectively. Their sum is shown in black. The photon detection threshold is fixed to $E_{\gamma}^{\rm th}=50~{\rm MeV}$. We assume the coupling $g_{ae\mu}=g_{ae\mu}^A=10^{-5}$.}
    \label{fig:rate_component_comparison}
\end{figure}

The production rate per kt$\cdot$yr from each contribution is displayed in Fig.~\ref{fig:rate_component_comparison}. We take ICARUS as a benchmark, corresponding to the photon detection threshold of $E_\gamma^{\rm th}=50~{\rm MeV}$.  We find that the tree-level coalescence process dominates ALP production. The finite soft-plus-virtual term gives a fractional correction to the coalescence rate, while the detectable radiative photon emission is more subdominant. This is expected as it is suppressed by additional $\alpha$ and is further restricted by the photon reconstruction threshold.

\section{Projected sensitivities}\label{sec:projected_sensitivities}

As we focus on ALP heavier than  muon, after production, ALP will travel a certain distance and then decay to an electron and a muon. The lab-frame partial decay width to $e^-\mu^+$ or $e^+\mu^-$, is
\begin{equation}\label{eq:decay_width_lab}
    \Gamma_a^{\rm lab}= \frac{ g_{ae\mu}^{2} \left[m_a^2-(m_\mu\mp m_e)^2\right] }{ 8\pi m_a^2 E_a } \sqrt{ \lambda(m_a^2,m_\mu^2,m_e^2) }\,,
\end{equation}
where $E_a$ is the ALP energy in the lab frame, and the sign convention follows from Eq.~\eqref{eq:Mcoal_squared_general_on_shell}.
For the tree-level coalescence process, and for the soft-plus-virtual correction, the underlying Born kinematics fixes
\begin{equation}\label{eq:Ea_coalescence_lab}
    E_a^{\rm coal} \simeq E_\mu^\star+m_e\,.
\end{equation}
By contrast, in radiative production process with a hard photon emission, the ALP energy is not fixed by $m_a$ alone, but instead depends on the radiative phase-space variable $t$ as
\begin{equation}\label{eq:Ea_radiative_lab}
    E^{\rm rad}_a(t) = \frac{m_e^2+m_a^2-t}{2m_e}\,.
\end{equation}

Without other decay modes, the total width is $2\Gamma_a^{\rm lab}$. The mean decay length of ALP is therefore
\begin{equation}\label{eq:decay_length}
    \lambda_a(E_a) = \frac{\beta_a}{2\Gamma_a^{\rm lab}}\,,
\end{equation}
where $\beta_a= \sqrt{1 - m_a^2/E_a^2}$.

In order to be differentiated from potential background, we require the ALP to travel a distance larger than the vertex resolution in an experiment before decay, i.e.,
\begin{equation}\label{eq:vertex_requirement}
    L\geq L_{\rm vtx}.
\end{equation}
This condition is represented schematically in
Fig.~(\ref{fig:LArTPC_signal_schematic}), where the production and decay vertices of ALP are spatially separated and displaced by a far enough distance. Motivated by the imaging capabilities of LArTPC detectors discussed above, we take
$L_{\rm vtx}^{\rm DUNE}=1~{\rm cm}$ and $L_{\rm vtx}^{\rm ICARUS}=1~{\rm mm}$. The probability that ALP travels at least $L_{\rm vtx}$  before decay is
\begin{equation}\label{eq:vertex_survival_probability}
    P_{\rm vtx} (E_a) = \exp \left[-\frac{L_{\rm vtx}}{\lambda_a (E_a)}\right].
\end{equation}
This includes the probability of ALP decaying inside the active volumes and creates a displaced vertex signature, and ALP escaping the detector before decaying, leaving a disappeared muon track. Hereafter, we do not distinguish these two and use ``displaced vertex'' to refer to both scenarios.  
Taking into account displaced vertex, the signal event rate is
\begin{equation}\label{eq:Rsig_vtx}
\begin{aligned}
    \mathcal{R}_{\rm sig}^{\rm vtx} = &\left[\mathcal{R}_{\rm coal}^{(0)} + \mathcal{R}_{\rm sv} \right] P_{\rm vtx}\!\left(E_a^{\rm coal}\right) \\
    &+ N_e \int dE_\mu\,\Phi_{\mu^+}(E_\mu) \int_{t_-}^{t_+} dt\, \frac{d\sigma_{\rm rad}}{dt} \\
    &\quad\,\, \times \Theta\!\left( E_\gamma^{\rm lab}(t)-E_\gamma^{\rm th} \right) P_{\rm vtx}\!\left(E_a^{\rm rad}(t)\right).
\end{aligned}
\end{equation}

\begin{figure*}[t]
    \centering
    \includegraphics[width=0.49\textwidth]{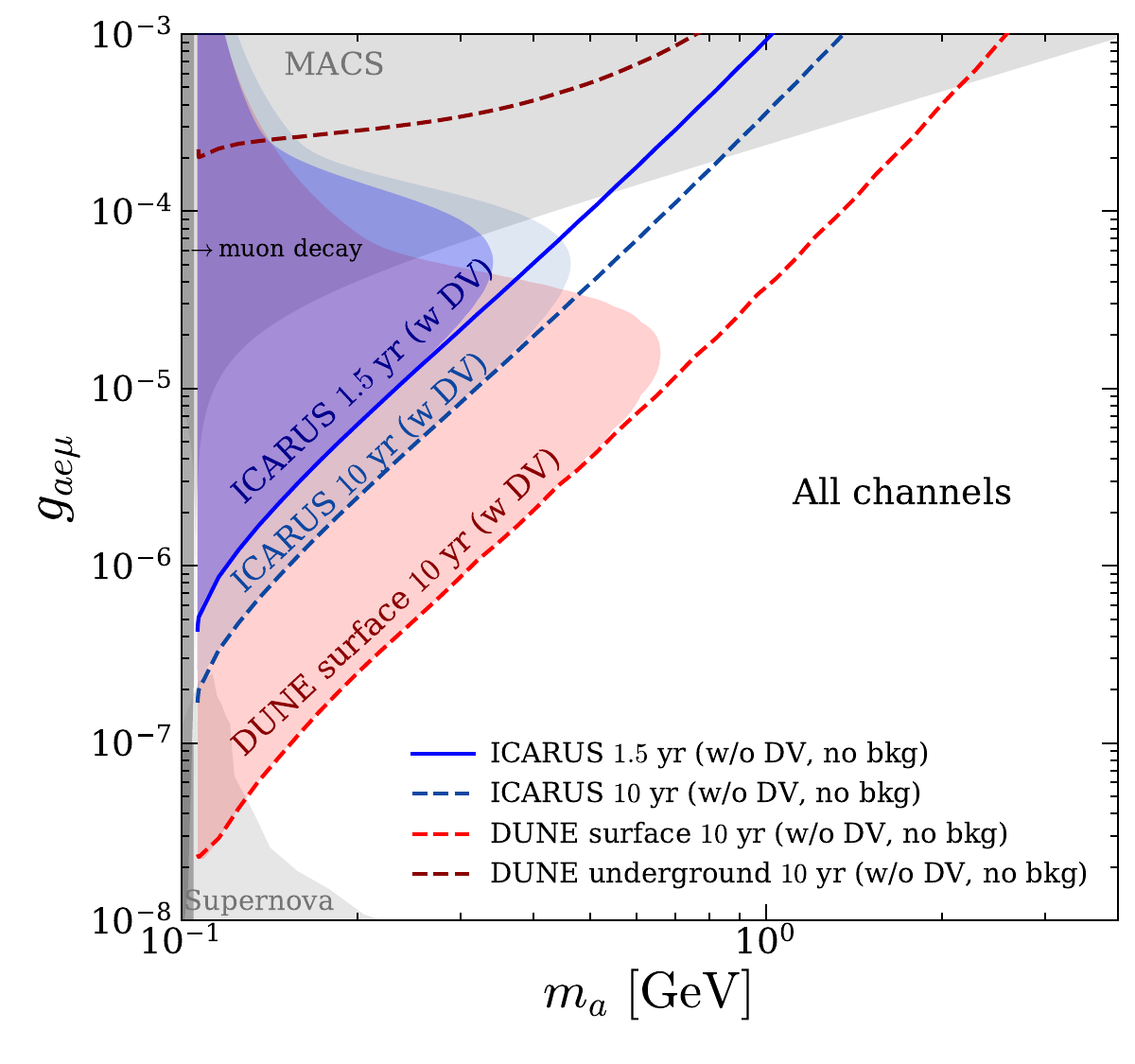}
    \includegraphics[width=0.49\textwidth]{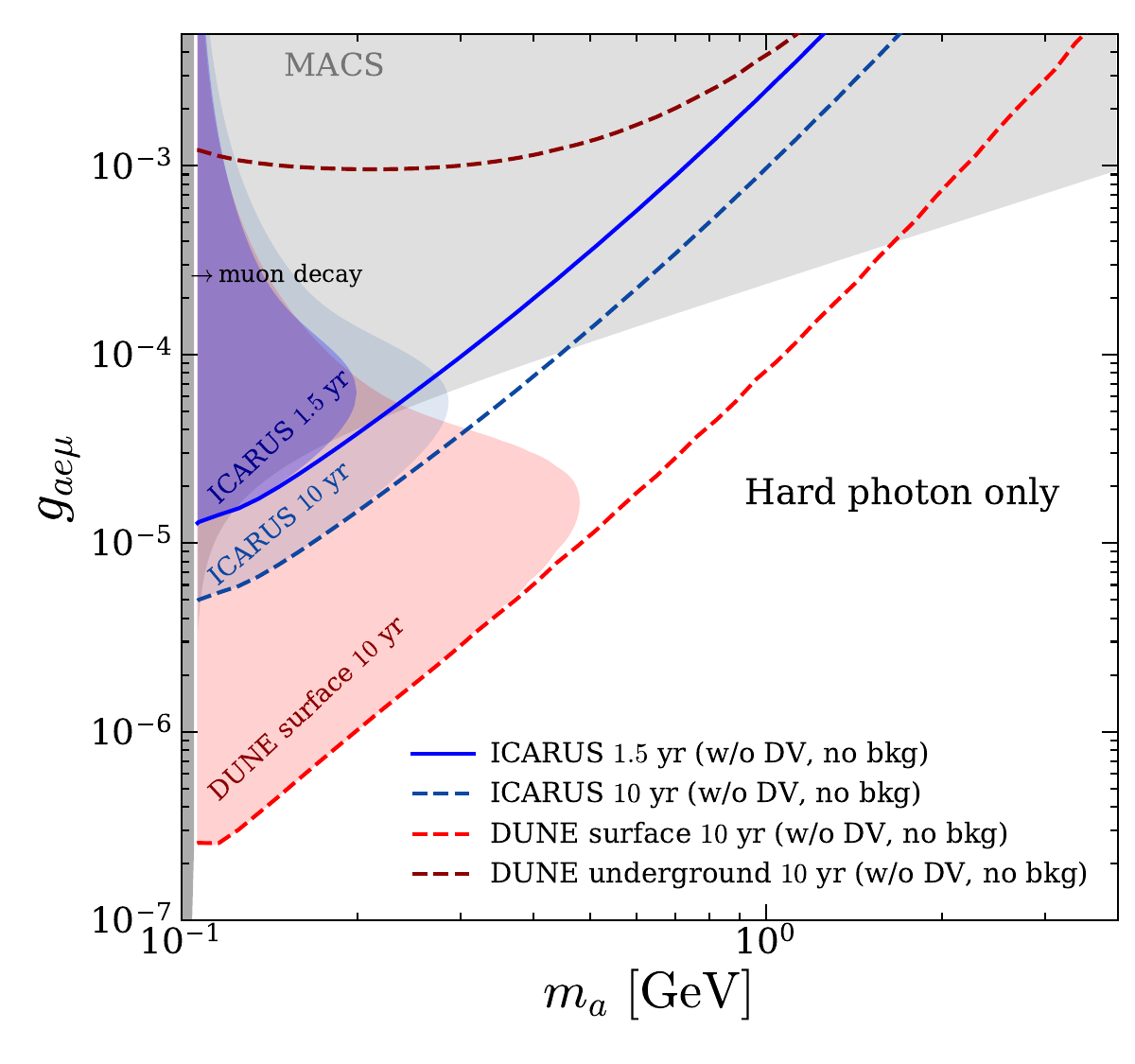}
    \caption{Projected $90\%$ C.L. sensitivity to the axial-vector LFV coupling $g_{ae\mu}$ from different experiments. The shaded regions show the sensitivity for ICARUS 1.5 year exposure (blue), 10 year exposure (navy), DUNE running near the surface (red), with displaced vertex (DV). The lines depict the sensitivity without the DV requirement, assuming no background; see text for details. The gray-shaded regions are excluded by the MACS experiment~\cite{Willmann:1998gd,Calibbi:2024rcm} and supernova~\cite{Huang:2025xvo,Huang:2025rmy}. \textit{Left:} The sensitivities including the contribution from all the production processes discussed in this work. \textit{Right:} Same as the left, but only including the contribution from radiative hard photon emission above the detection threshold.}
    \label{fig:total_production_sensitivity}
\end{figure*}

We present the projected sensitivity of LArTPC experiments to the axial-vector LFV coupling $g_{ae\mu}$ in Fig.~\ref{fig:total_production_sensitivity}. Assuming no background, 
the $90\%$ C.L. sensitivity is obtained by requiring the total number of events from all processes $N_{\rm total} \geq 2.3$. We also rederive the constraints from muonium--antimuonium conversion  in the MACS experiment~\cite{Willmann:1998gd,Calibbi:2024rcm} assuming axial vector-only coupling and the limits from low energy supernova~\cite{Huang:2025xvo,Huang:2025rmy} are also shown for comparison. In the future, MACE experiment is expected to further enhance the sensitivity from muonium--antimuonium conversion~\cite{Bai:2024skk}.

We take four experimental benchmarks for the sensitivity projection: ICARUS existing 1.5 year data, ICARUS 10 year data, DUNE 10 year data running underground, and DUNE 10 year data running in a shallow site.

We show the sensitivities in colored regions. The lower boundary of the regions is set by the production rate of ALP, while the upper boundary is set by the displaced vertex requirement. We also extend the lower boundary beyond the sensitivity regions, which represents the sensitivity reach without the displaced vertex requirement. It can be seen that the existing 1.5 year ICARUS data can already probe the $g_{ae\mu}$ parameter space below the MACS exclusion region. In particular, at low ALP mass, it surpasses the MACS limit by more than one order of magnitude. At higher ALP masses, the kinematic threshold for production shifts to higher incident muon energies. Since the high-energy muon flux falls with energy, the resulting sensitivity is correspondingly reduced. 10 year ICARUS data will modestly improve the sensitivity. As the total number of events increases with experimental time $T$, the sensitivity on $g_{ae\mu}$ scales as $T^{-1/2}$. The upper boundary of the sensitivity region will improve slightly with larger exposure time.

Despite the much larger detector mass, the expected DUNE sensitivity is weaker than MACS and ICARUS. This is because the DUNE far detector will be deployed deep underground, which reduces the muon flux by orders of magnitude, particularly for low energy muons. To show how the sensitivity changes with depth, we assume a hypothetical DUNE-like detector operating near the surface. The surface run will reach a sensitivity better than MACS by up to about three orders of magnitude. The upper boundary of the sensitivity region is less stringent than that of ICARUS because we assume a poorer vertex reconstruction resolution for DUNE. This limitation is expected to be alleviated by future upgrades to the DUNE detector.

Although the results in Fig.~\ref{fig:total_production_sensitivity} are for axial-vector coupling, they can be conveniently recasted for other choices of $g_{ae\mu}^{V}$ and $g_{ae\mu}^{A}$. For the dominant tree-level coalescence process, the ratio of Born rates assuming pure-vector and pure-axial vector couplings is
\begin{equation}\label{eq:vector_axial_coal_ratio}
    \frac{R_{\rm coal,V}^{(0)}} {R_{\rm coal,A}^{(0)}} = \frac{{g_{ae\mu}^V}^2}{{g_{ae\mu}^A}^2}\frac{ m_a^2-(m_\mu+m_e)^2 }{ m_a^2-(m_\mu-m_e)^2 }.
\end{equation}
With $g_{ae\mu}^V=g_{ae\mu}^A$, the ratio only deviates from 1 when $m_a$ is very close to $m_\mu+m_e$. Therefore the constraints on axial-vector coupling apply equally to the vector coupling in the majority of the parameter space.

\section{Detector topology and possible background}
\label{sec:topology}

The process we focus on $\mu^+ + e^- \rightarrow a\rightarrow \mu^\pm + e^\pm$ has distinct signatures at LArTPC. The atmospheric muon will leave a track in the detector before interaction. At the interaction vertex, ALP is produced without any nuclear recoil or hadronic fragment. When ALP decays, it produces a muon and electron, initiating a muon track and an electromagnetic shower at the decay vertex. Since ICARUS and DUNE have good vertex resolution, if ALP is long-lived, such production and decay processes will be well reconstructed basically without irreducible Standard Model (SM) background. If ALP escapes the detector without decaying, the production of ALP would yield a muon track that terminates abruptly within the active volume, without an outgoing charged particle. The absence of an endpoint Bragg peak helps distinguish this signal from ordinary stopping muons.

Without a displaced vertex, several SM processes can mimic ALP production and decay. First, muon can scatter with the nucleus and produce an electron-positron pair in the Bethe-Heitler process $\mu^\pm + N \rightarrow \mu^\pm +e^++e^-+N$. If the electron or positron is not energetic enough to be reconstructed, the event topology appears to be similar to the ALP-involved process. This will be the dominant background. Secondly, muon can scatter with the electron and ionize it. However, the ionized electron energy is typically much smaller than the muon energy. Reconstructing the invariant mass of the final state muon and electron will greatly suppress both SM backgrounds. In addition, the SM processes will leave nuclear recoils, which can potentially be resolved in the LArTPC. We leave this for future work. For completeness, we also show the projected sensitivity in Fig.~\ref{fig:total_production_sensitivity} without the displaced vertex criterion, allowing to extend the sensitivity to larger ALP masses. A dedicated study of the background and cuts is therefore essential in this regime.

If a hard photon is emitted and reconstructed in ALP production, the background is expected to be cleaner. The dominant background is radiative trident production $\mu^\pm+N\rightarrow \mu^\pm+ e^++e^-+\gamma+N$, when the electron or positron is missed in the detector. This process is more suppressed compared with Bethe-Heitler pair production as additional photon production is involved. Moreover, the photon energy is more correlated with the incoming muon energy in the ALP production process, while the phase space of photon in radiative trident production is more relaxed. The invariant mass cut will further reduce the background. The sensitivity exploiting only the detectable photon ALP production process is shown in the right panel of Fig.~\ref{fig:total_production_sensitivity}. The sensitivity is weakened by about an order of magnitude but remains competitive.

It is also possible to look for such processes in other neutrino experiments. However, their sensitivity will not be as good as that of LArTPC, mainly due to limitations in vertex reconstruction and particle identification. For instance, the JUNO detector with 20 kt liquid scintillator can potentially reach the spatial resolution of 10~cm~\cite{Qian:2021vnh}, while IceCube, the cubic kilometer ice Cherenkov detector, typically requires double cascades to be separated by tens of meters to be resolved~\cite{IceCube:2020fpi}.

It is important to note that the analysis in this work does not restrict to flavor-violating ALPs. Although the ALP-electron-muon coupling $g_{a e\mu}$ is essential for the production of ALP in muon-electron scattering, ALP may decay to different final states depending on the strength of different couplings. For example, a large enough $g_{aee}$ coupling would cause ALP to decay dominantly into an electron-positron pair, which manifests as two electromagnetic showers. $g_{a\mu\mu}$ coupling will also enable ALP decaying to two muons, leaving two muon tracks. There is little or no irreducible SM background even without displaced vertex, mainly because the muon number is changed before and after the interactions. Although a detailed study is deferred to future work, we stress that the analysis will provide a unique way to study the flavor structure of ALP by identifying both the flavor-diagonal and flavor-voilating components of ALP-fermion couplings. 

\section{Conclusion}\label{sec:conclusion}

We have investigated the production and decay of ALPs when atmospheric muons scatter with electrons, which may provide distinct detection signatures in neutrino experiments. With precise calculation of the cross sections and the event rates, we find ICARUS and DUNE, when operating near the Earth surface, can probe the ALP parameter space orders of magnitude below the existing constraints from muonium-antimuonium conversion, in particular for ALP heavier than the muon.

As ICARUS has already been running for years, a reanalysis of the ICARUS data to search for the displaced-vertex signature in muon scattering will provide stringent constraints on ALP coupling. Even without a displaced vertex, a dedicated background analysis will also extend the sensitivity to larger ALP mass.

Although a flavor-violating interaction is required for ALP production, examining the decay signature will provide a powerful probe of the flavor structure of ALPs. We leave this for future analysis.

\section*{Acknowledgements}
We thank Lorenzo Calibbi and Lei Wu for useful correspondence.
ZL and JL 
are supported by the 
National Natural Science Foundation of 
China (NSFC) under Grant No.\ 12275128. 
NS is supported by the NSFC Project No. 12475110, No. 12347105, No. 12441504 and No. 12447101.

\onecolumngrid
\appendix

\section{Matrix element and kinematics in the radiative process }\label{sec:app_amplitude}

In this appendix we collect the exact tree-level input for the radiative process $\mu^+(k_\mu)+e^-(k_e)\to a(k_a)+\gamma(q)$. Using the convention in Eq.~\eqref{eq:Lagrangian_density_rewrite}, the radiative amplitude can be written as 
\begin{equation}\label{eq:app_Mrad}
\begin{aligned}
    \mathcal{M}_{\rm rad} =-i\, e\,\bar{v}(k_\mu) \Bigg[ \gamma^\rho \frac{(q\!\!\!/-k\!\!\!/_{\mu})+m_\mu} {(q-k_\mu)^2-m_\mu^2} \left(g_{ae\mu}^{V}+g_{ae\mu}^{A}\gamma_5\right) + \left(g_{ae\mu}^{V}+g_{ae\mu}^{A}\gamma_5\right) \frac{(k\!\!\!/_{e}-q\!\!\!/)+m_e} {(k_e-q)^2-m_e^2} \gamma^\rho \Bigg] u(k_e)\, \varepsilon_\rho^*(q)\,.
\end{aligned}
\end{equation}
With the Mandelstam variables $s\equiv(k_e+k_\mu)^2$ and $t\equiv(k_e-k_a)^2=(k_\mu-q)^2$, the spin-averaged squared amplitude can be written as 
\begin{equation}\label{eq:app_Mrad_squared}
    \overline{|\mathcal{M}_{\rm rad}|^2} = -4\pi\alpha\, \frac{ |g_{ae\mu}^{A}|^2 \mathcal{N}_A+|g_{ae\mu}^{V}|^2 \mathcal{N}_V } {(m_\mu^2-t)^2\left(m_a^2+m_\mu^2-s-t\right)^2}\,.
\end{equation}
The absolute-value squares in Eq.~\eqref{eq:app_Mrad_squared} are retained to accommodate general complex LFV couplings. The vector--axial interference terms vanish in the spin-averaged squared amplitude. 
In Eq.~\eqref{eq:app_Mrad_squared} the numerator has
\begin{equation}
    \begin{aligned}
        \mathcal{N}_A=&\ m_\mu^2 (3 m_a^6 + m_a^4 (-4 m_e^2 + 4 m_e m_\mu + m_\mu^2 - 5 s)+  s (-2 m_e^2 (m_e - m_\mu)^2 + m_\mu^2 s - s^2)  \\
        &\  +  m_a^2 (2 (m_e - m_\mu)^3 (m_e + m_\mu) + 4 m_e (m_e - m_\mu) s +  3 s^2))+ (-m_a^6 + m_a^4 (2 m_e^2 - 4 m_\mu^2 + s) \\
        &\  +  m_a^2 (-2 (m_e - m_\mu)^3 (m_e + m_\mu) + 4 m_\mu (-m_e + m_\mu) s - s^2) + s (2 (m_e - m_\mu)^2 (m_e^2 + m_\mu^2) \\
        &\ -  2 (m_e^2 - 2 m_e m_\mu + 2 m_\mu^2) s + s^2)) t + (m_a^4 +     s (-2 (m_e - m_\mu)^2 + s)) t^2\,, \\
    \end{aligned}
    \label{eq:app_NA}
\end{equation}
and
\begin{equation}
    \begin{aligned}
        \mathcal{N}_V=&\ m_\mu^2 (3 m_a^6 + m_a^4 (-4 m_e^2 - 4 m_e m_\mu + m_\mu^2 - 5 s) +  s (-2 m_e^2 (m_e + m_\mu)^2 + m_\mu^2 s - s^2) \\
        &\ + m_a^2 (2 (m_e - m_\mu) (m_e + m_\mu)^3 + 4 m_e (m_e + m_\mu) s +  3 s^2)) + (-m_a^6 + m_a^4 (2 m_e^2 - 4 m_\mu^2 + s) \\
        &\ +  m_a^2 (-2 (m_e - m_\mu) (m_e + m_\mu)^3 + 4 m_\mu (m_e + m_\mu) s - s^2) +  s (2 (m_e + m_\mu)^2 (m_e^2 + m_\mu^2) \\
        &\ - 2 (m_e^2 + 2 m_e m_\mu + 2 m_\mu^2) s + s^2)) t + (m_a^4 +  s (-2 (m_e + m_\mu)^2 + s)) t^2 .
    \end{aligned}
    \label{eq:app_NV}
\end{equation}
%It can be verified 
Note that $\mathcal{N}_A=\mathcal{N}_V$ in the $m_e=0$ limit, which also recovers Eq.~\eqref{eq:Mradsimp}. 

In the center-of-mass (CM) frame, 
the Mandelstam variable $t\equiv(k_e - k_a)^2$ expands as
\begin{equation}
    t= k_e^2 + k_a^2 - 2k_e \cdot k_a
    =m_e^2 + m_a^2 -2E_e^{\rm CM}E_a^{\rm CM} +2|\mathbf{k}_e|_{\rm CM} |\mathbf{k}_a|_{\rm CM}\cos\theta_{ea},
\end{equation}
where $\theta_{ea}$ is the angle between the incoming electron and the outgoing ALP. The corresponding energies are
\begin{equation}\label{eq:app_CM_energies}
    E_e^{\rm CM}=\frac{s+m_e^2-m_\mu^2}{2\sqrt{s}}, \qquad E_a^{\rm CM}=\frac{s+m_a^2}{2\sqrt{s}},
\end{equation}
and the magnitudes of their three-momenta are
\begin{equation}\label{eq:app_CM_momenta}
    |\mathbf{k}_e|_{\rm CM} =\frac{\sqrt{\lambda(s,m_\mu^2,m_e^2)}}{2\sqrt{s}}, \qquad |\mathbf{k}_a|_{\rm CM} =\frac{s-m_a^2}{2\sqrt{s}}.
\end{equation}
Since $-1\leq\cos\theta_{ea}\leq1$, the physical kinematic limits of $t$ are obtained at $\cos\theta_{ea}=\pm1$, yielding
\begin{equation}\label{eq:app_t_range}
    t_\pm = m_e^2+m_a^2 -2E_e^{\rm CM}E_a^{\rm CM} \pm2|\mathbf{k}_e|_{\rm CM}
        |\mathbf{k}_a|_{\rm CM}.
\end{equation}
Substituting the CM energies and three-momenta given above, we obtain the following Lorentz-invariant expression for the kinematic limits,
\begin{equation}\label{eq:app_t_range_exact}
    t_{\pm} = - \frac{s-m_a^2}{2s} \left( s+m_\mu^2-m_e^2 \mp \sqrt{\lambda(s,m_\mu^2,m_e^2)} \right)+m_\mu^2,
\end{equation}
which is Eq.~{\eqref{eq:t_pm_expression}} in the main text.

To impose the photon detection threshold, we relate the photon energy to the Mandelstam variable $t$ in the lab frame. With the target electron at rest, $k_e=(m_e,\mathbf{0})$, the definition of $t$ gives
\begin{equation}\label{eq:app_Ea_lab_t}
    t=m_e^2+m_a^2-2m_eE_a^{\rm lab}.
\end{equation}
Using energy conservation, the laboratory-frame photon energy is then
\begin{equation}\label{eq:app_Egamma_lab_t}
    E_\gamma^{\rm lab}(t) =E_\mu+m_e-E_a^{\rm lab} =E_\mu+m_e-\frac{m_e^2+m_a^2-t}{2m_e}=\frac{s-m_a^2+t-m_\mu^2}{2m_e}.
\end{equation}
The photon detection threshold can therefore be imposed directly through the condition $E_\gamma^{\rm lab}(t)>E_\gamma^{\rm th}$ in the phase-space integration.

The differential cross section for the radiative process is
\begin{equation}\label{eq:app_dsigma_rad}
    \frac{d\sigma_{\rm rad}}{dt} = \frac{\overline{|\mathcal{M}_{\rm rad}|^2}} {16\pi\lambda(s,m_\mu^2,m_e^2)}.
\end{equation}
Integrating over the physical kinematic range and imposing the photon detection threshold, we obtain
\begin{equation}\label{eq:app_sigma_h}
    \sigma_{\rm h} = \int_{t_-}^{t_+}dt\, \frac{d\sigma_{\rm rad}}{dt}\Theta\!\left(E_\gamma^{\rm lab}(t) -E_\gamma^{\rm th}\right)\,.
\end{equation}

\section{Tree-level coalescence cross section and its finite soft-plus-virtual correction}
\label{sec:app_coalescence}

In this appendix we provide comprehensive calculations of the coalescence process $e^-\mu^+\to a$. We first derive the tree-level scattering cross section, and then present the finite soft-plus-virtual corrections.

\subsection{Cross section for the tree-level coalescence process}
\label{sec:app_coalescence_normalization}

We first calculate the coalescence matrix element for the general vector and axial-vector coupling coefficients in Eq.~\eqref{eq:Lagrangian_density_rewrite}. For $\mu^+(k_\mu)+e^-(k_e)\to a$, the tree-level amplitude is
\begin{equation}\label{eq:app_Mcoal_general}
    \mathcal{M}_{\rm coal}^{(0)} =-i \bar v(k_\mu) \left( g_{ae\mu}^{V}+g_{ae\mu}^{A}\gamma_5 \right) u(k_e).
\end{equation}
The spin-averaged squared matrix element is
\begin{equation}\label{eq:app_trace_Mcoal_general}
    \overline{|\mathcal{M}_{\rm coal}^{(0)}|^2} = \frac{1}{4} {\rm Tr} \left[ (\slashed{k}_\mu-m_\mu)  (g_{ae\mu}^{V}+g_{ae\mu}^{A}\gamma_5) (\slashed{k}_e+m_e) (g_{ae\mu}^{V*}-g_{ae\mu}^{A*}\gamma_5) \right].
\end{equation}
The interference terms proportional to $g_{ae\mu}^{V}g_{ae\mu}^{A*}$ or $g_{ae\mu}^{A}g_{ae\mu}^{V*}$ vanish after the unpolarized spin sum, because the corresponding traces contain a single $\gamma_5$. 
Thus
\begin{equation}\label{eq:app_Mcoal_squared_general}
\begin{aligned}
    \overline{|\mathcal{M}_{\rm coal}^{(0)}|^2} =
    &|g_{ae\mu}^{V}|^2 \left( k_\mu\cdot k_e-m_\mu m_e \right) + |g_{ae\mu}^{A}|^2 \left( k_\mu\cdot k_e+m_\mu m_e \right) \\
    = &\frac{1}{2}|g_{ae\mu}^{V}|^2 \left[ s-(m_\mu+m_e)^2 \right] + \frac{1}{2}|g_{ae\mu}^{A}|^2 \left[ s-(m_\mu-m_e)^2 \right].
\end{aligned}
\end{equation}
We recover Eq.~\eqref{eq:Mcoal_squared_general_on_shell} at the coalescence point $s=m_a^2$. 
The tree-level cross section in the lab frame is
\begin{equation}\label{eq:app_sigma_coal_initial}
    \sigma_{\rm coal}^{(0)} = \frac{\overline{|\mathcal{M}_{\rm coal}^{(0)}|^2}} {4|\mathbf{k}_\mu|_{\rm CM}\sqrt{s}}\, \frac{2\pi}{2E_a}\, \delta(E_\mu+m_e-E_a).
\end{equation}
where $|\mathbf{k}_\mu|_{\rm CM} = \sqrt{\lambda(m_a^2,m_\mu^2,m_e^2)}/2m_a$ and $E_a = \sqrt{E_\mu^2 - m_\mu^2 + m_a^2}$.
After evaluating the delta function, we arrive at the cross section in Eq.~\eqref{eq:sigma_coal_main}.

\subsection{Derivation of the finite soft-plus-virtual cross section}
\label{sec:app_finite_functions}

We now evaluate the next-to-leading-order (NLO) correction to the tree-level coalescence process, including the renormalized one-loop virtual correction, and radiative production in the soft-photon limit, as illustrated in Fig.~\ref{fig:production_feynman_diagrams} (b) and (c). 
We focus on the pure axial-vector interaction used in the numerical analysis. The leading soft-photon correction derived below is universal and factorizes from the Born amplitude, whereas the finite virtual correction is evaluated only for the axial-vector interaction. A complete NLO treatment of the pure-vector case can be derived similarly to the pure-axial-vector case. The soft-plus-virtual correction to the coalescence cross section can be written as
\begin{equation}\label{eq:app_unres_decomposition}
    \sigma_{\rm sv}= \sigma_{\rm coal}^{(0)} \left( \delta_{\rm v} +\delta_{\rm s} \right),
\end{equation}
where $\delta_{\rm v}$ and $\delta_{\rm s}$ denote the relative virtual and real-soft corrections normalized to the Born coalescence cross section, respectively. Unless otherwise stated, all quantities in this subsection are evaluated in the laboratory frame with the target electron at rest.

\subsubsection{Contribution from real soft photon}

We first consider the radiative process $e^-(k_e)+\mu^+(k_\mu)\to a(k_a)+\gamma(q)$ in the limit in which the photon momentum is soft relative to the hard external momenta. In this limit, the photon does not resolve the hard coalescence process, and emission from the two incoming charged legs factorizes from the coalescence amplitude. 
The two exact real-emission amplitudes are
\begin{equation}\label{eq:app_exact_real_amplitudes_soft}
    \begin{aligned}
        \mathcal{M}_{\mu} & =-i e g_{ae\mu\, }^A\bar{v}(k_\mu) \gamma^{\rho} \frac{\slashed q - \slashed k_{\mu}+ m_\mu}{(q-k_\mu)^2 - m_\mu^2} \gamma^5 u(k_e)\,\epsilon_{\rho}^* (q),\\
        \mathcal{M}_{e} &=-i e g_{ae\mu}^A\, \bar v(k_{\mu}) \gamma^{5} \frac{\slashed k_{e}-\slashed q+m_{e}} {(k_{e}-q)^{2}-m_{e}^{2}}
    \gamma^{\rho}u(k_{e})\,
    \epsilon_{\rho}^{*}(q).
    \end{aligned}
\end{equation}
The denominators of the propagators can be simplified as
\begin{equation}\label{eq:app_soft_denominator_approximation}
    (q-k_{\mu})^{2}-m_{\mu}^{2} = -2k_{\mu}\cdot q,\qquad
    (k_{e}-q)^{2}-m_{e}^{2} =  -2k_{e}\cdot q\,.
\end{equation}
The $\slashed{q}$ in the numerators of the propagators can be ignored in the soft photon approximation. Using the on-shell relations
\begin{equation}\label{eq:app_on_shell_soft_identities}
    (\slashed k_{e}+m_{e})\gamma^{\rho}u(k_{e}) = 2k_{e}^{\rho}u(k_{e}),
    \qquad \bar v(k_{\mu})\gamma^{\rho} (-\slashed k_{\mu}+m_{\mu}) = -2k_{\mu}^{\rho}\bar v(k_{\mu}),
\end{equation}
the two amplitudes reduce to
\begin{equation}\label{eq:app_individual_soft_amplitudes}
    \begin{aligned}
        \mathcal{M}_{e}^{\rm soft} &= -e\mathcal{M}_{\rm coal}^{(0)} \frac{k_{e}\cdot\epsilon^{*}(q)} {k_{e}\cdot q}, \\
        \mathcal{M}_{\mu}^{\rm soft} &= +e\mathcal{M}_{\rm coal}^{(0)} \frac{k_{\mu}\cdot\epsilon^{*}(q)} {k_{\mu}\cdot q}.
    \end{aligned}
\end{equation}
Adding the contributions from the two incoming charged legs, we obtain the leading soft amplitude in factorized form
\begin{equation}\label{eq:app_Msoft_factorization}
    \mathcal{M}_{\rm soft} = e\,\mathcal{M}_{\rm coal}^{(0)} \left[ \frac{k_\mu\cdot\varepsilon^*(q)} {k_\mu\cdot q} - \frac{k_e\cdot\varepsilon^*(q)} {k_e\cdot q} \right].
\end{equation}
The relative minus sign follows from the opposite electric charges of the incoming $e^-$ and $\mu^+$. 

Introducing the eikonal current
\begin{equation}\label{eq:app_eikonal_current}
    J^\rho(q) \equiv \frac{k_e^\rho}{k_e\cdot q} - \frac{k_\mu^\rho}{k_\mu\cdot q},
\end{equation}
one has $q_\rho J^\rho(q)=0$, 
and the polarization sum reads 
\begin{equation}
     \sum_{\lambda} \epsilon_\rho^{(\lambda)*}(q) \epsilon_\sigma^{(\lambda)}(q) = -g_{\rho\sigma} + \frac{q_\rho q_\sigma}{q^2}.
\end{equation}
The gauge-dependent part of the photon polarization sum therefore drops out, and the spin-averaged squared amplitude factorizes as
\begin{equation}\label{eq:app_Msoft_squared}
    \overline{|\mathcal{M}_{\rm soft}|^2} = e^2\, \overline{|\mathcal{M}_{\rm coal}^{(0)}|^2} \left[-J^2(q)\right],
\end{equation}
with
\begin{equation}\label{eq:app_eikonal_square}
    -J^2(q) = -\frac{m_e^2}{(k_e\cdot q)^2} -\frac{m_\mu^2}{(k_\mu\cdot q)^2} + \frac{2k_e\cdot k_\mu}
{(k_e\cdot q)(k_\mu\cdot q)}.
\end{equation}
At leading order in the soft expansion, the radiative phase space factorizes into the Born coalescence phase space and the photon phase-space measure, up to terms suppressed by the photon energy relative to the hard scale of the process. The real-soft cross section is therefore proportional to $\sigma_{\rm coal}^{(0)}$.

For a massless photon, the eikonal denominators $k_e\cdot q$ and $k_\mu\cdot q$ vanish linearly with $E_\gamma$ in the soft limit. Consequently, $-J^2(q)$ scales as $E_\gamma^{-2}$, while the photon phase-space measure contributes $E_\gamma\,\mathrm dE_\gamma$. The resulting energy integral diverges logarithmically at its lower limit. We regulate it by assigning the photon a fictitious mass $\lambda_{\rm IR}$, so that $E_\gamma=\sqrt{|\mathbf q|^2+\lambda_{\rm IR}^2}$.
Integrating up to the photon reconstruction threshold in the lab frame gives the relative real-soft correction,
\begin{equation}\label{eq:app_real_soft_phase_space}
    \delta_{\rm s} = \frac{e^2}{2 (2\pi)^3} \int_{E_\gamma\leq E_\gamma^{\rm th}}\frac{\mathrm{d}^3q}{E_\gamma} [-J^2(q)].
\end{equation}

To evaluate this integral, we introduce the photon velocity $\beta=|\mathbf q|/E_\gamma$. The angular dependence of the real-soft eikonal factor in Eq.~\eqref{eq:app_eikonal_square} can then be collected into the dimensionless function
\begin{equation}\label{eq:app_Asoft_definition}
    A(\beta) \equiv \frac{1}{4\pi}\int d\Omega\,E_\gamma^2[-J^2(q)] .
\end{equation}
Performing the angular integral gives
\begin{equation}\label{eq:app_Asoft}
    A(\beta) = -1 - \frac{m_\mu^2}{E_\mu^2-p_\mu^2\beta^2} + \frac{E_\mu}{p_\mu\beta} \ln \frac{E_\mu+p_\mu\beta}{E_\mu-p_\mu\beta}.
\end{equation}
Its endpoint value is
\begin{equation}\label{eq:app_Asoft_endpoint}
    A(1)=B(\beta_{e\mu})\equiv\frac{1}{\beta_{e\mu}} \ln\frac{1+\beta_{e\mu}}{1-\beta_{e\mu}} -2\,,
\end{equation}
where
\begin{equation}\label{eq:app_beta_emu}
    \beta_{e\mu} = \sqrt{1-\frac{4m_e^2m_\mu^2}{(s-m_e^2-m_\mu^2)^2}} = \frac{|\mathbf{k}_\mu|}{E_\mu}.
\end{equation}

To separate the infrared logarithm from the finite part, we introduce a hyperbolic variable $y$ following Ref.~\cite{Govindarajan:2018yko}. The photon mass-shell condition then gives
\begin{equation}\label{eq:app_photon_rapidity}
    E_\gamma=\lambda_{\rm IR}\cosh y,\qquad |\mathbf q|=\lambda_{\rm IR}\sinh y,\qquad \beta=\tanh y.
\end{equation}
The reconstruction threshold $E_\gamma^{\rm th}$ sets the upper integration limit $y_{\max}=\operatorname{arcosh}(E_\gamma^{\rm th}/\lambda_{\rm IR})$. Using $\mathrm d|\mathbf q|/E_\gamma=\mathrm dy$ and the angular function $A(\beta)$ defined above, we obtain
\begin{equation}
    \delta_{\rm s} =\frac{\alpha}{\pi} \int \frac{|\mathbf q|^2\,\mathrm d|\mathbf q|}{E_\gamma^3}\,A(\beta) =\frac{\alpha}{\pi} \int_0^{y_{\max}}\mathrm dy\,\tanh^2y\,A(\tanh y).
\end{equation}
As $y\to\infty$, the radial integrand $\tanh^2y\,A(\tanh y)$ approaches $A(1)=B(\beta_{e\mu})$. To isolate the infrared logarithm, we add and subtract $A(1)$ in the integrand and obtain
\begin{equation}\label{eq:app_delta_s}
    \delta_{\rm s} =\frac{\alpha}{\pi}\bigg[ B(\beta_{e\mu})y_{\max}+\int_0^{y_{\max}}dy\, \left( \tanh^2 y\,A(\tanh y) -B(\beta_{e\mu}) \right) \bigg].
\end{equation}
For $\lambda_{\rm IR} \ll E_{\gamma}^{\rm th}$, the upper limit has the expansion $y_{\rm max} = \ln\left(2E_\gamma^{\rm th}/\lambda_{\rm IR}\right) + \mathcal{O}(\lambda_{\rm IR}^2 / (E_{\gamma}^{\rm th})^2)$.
The subtracted integrand in Eq.~\eqref{eq:app_delta_s} falls as $e^{-2y}$ at large $y$. Keeping the infrared logarithm and the finite term, we obtain
\begin{equation}\label{eq:app_deltaR_soft}
    \delta_{\rm s}\simeq \frac{\alpha}{\pi} \left[ B(\beta_{e\mu}) \ln\left(\frac{2E_\gamma^{\rm th}} {\lambda_{\rm IR}}\right) +C_s^{\rm finite}(s,m_e,m_\mu) \right] ,
\end{equation}
where
\begin{equation}\label{eq:app_Creal_FT}
    C_{\rm s}^{\rm finite}(s,m_e,m_\mu) = \int_0^\infty dy\, \left[ \tanh^2 y\,A(\tanh y) -B(\beta_{e\mu}) \right].
\end{equation}

The finite remainder $C_{\rm s}^{\rm finite}$ depends only on the physical kinematics. In the limit $\lambda_{\rm IR}\to0$, it is independent of both the infrared regulator and $E_\gamma^{\rm th}$. Consequently, the threshold dependence of the real-soft correction at this order is contained entirely in the logarithmic term in Eq.~\eqref{eq:app_deltaR_soft}.

\subsubsection{Renormalized virtual correction}

The virtual contribution consists of the one-particle-irreducible photon-exchange vertex, the external-leg residue contributions, and the local counterterm associated with the LFV coupling. The charged external fields are renormalized on shell, while $g_{ae\mu}$ is renormalized in the $\overline{\rm MS}$ scheme. 

The renormalized virtual amplitude is the sum of the photon-exchange loop amplitude and the counterterm amplitude,
\begin{equation}\label{eq:app_Mvirt_ren}
    \mathcal{M}_{\rm v}^{\rm ren} = \mathcal{M}_{\rm loop} +  \mathcal{M}_{\rm ct},
\end{equation}
where
\begin{align}
        \mathcal M_{\rm loop} ={}&+{\mu}_R^{3\epsilon_{\rm UV}/2} g_{ae\mu}(\mu_R)e^2 \int\frac{\mathrm d^d\ell}{(2\pi)^d} \frac{ \bar v(k_\mu)\gamma^\rho (\slashed{k}_\mu+\slashed{\ell}-m_\mu) \gamma^5 (\slashed{k}_e-\slashed{\ell}+m_e) \gamma_\rho u(k_e) }{D_0D_1D_2},
        \label{eq:app_M1PI}\\
        \mathcal M_{\rm ct} ={}&\delta Z_{1,ae\mu}\mathcal M_{\rm coal}^{(0)} \equiv \left(\delta Z_g^{\overline{\rm MS}} +\frac12\delta Z_2^{e,\rm OS} +\frac12\delta Z_2^{\mu,\rm OS}\right)\mathcal M_{\rm coal}^{(0)}. \label{eq:app_Mct}
\end{align}
Here $\mathcal M_{\rm loop}$ is the one-loop photon-exchange amplitude. We use dimensional regularization in $d = 4-\epsilon_{\rm UV}$ dimensions and introduce the mass scale $\mu_R$ to keep $e$ and $g_{ae\mu}$ dimensionless. In $\mathcal M_{\rm ct}$, $\delta Z_g^{\overline{\rm MS}}$ is the counterterm coefficient for the LFV coupling, and $\delta Z_2^{e, \rm OS}$ and $\delta Z_2^{\mu, \rm OS}$ are the on-shell field strength counterterms for the electron and muon, respectively.
With $\ell$ denoting the virtual photon momentum, the denominators for the photon, muon, and electron propagators are
\begin{equation}\label{eq:app_virtual_denominators}
    \begin{aligned}
        D_0 &= \ell^2-\lambda_{\rm IR}^2+i0,\\
        D_1 &= (\ell+k_\mu)^2-m_\mu^2+i0,\\
        D_2 &= (\ell-k_e)^2-m_e^2+i0.
    \end{aligned}
\end{equation}
The same fictitious photon mass $\lambda_{\rm IR}$ introduced in the real-soft calculation regulates the infrared divergence, while $i0$ denotes the usual Feynman prescription.

The relative virtual correction to the coalescence cross section is obtained from the interference between the Born amplitude and the renormalized virtual amplitude. At NLO, it is given by
\begin{equation}\label{eq:app_delta_v_interference}
    \delta_{\rm v} \equiv \frac{ 2\,{\rm Re}\sum_{\rm spins} \left[ \mathcal{M}_{\rm coal}^{(0)*}  \mathcal{M}_{\rm v}^{\rm ren} \right] }{ \sum_{\rm spins} |\mathcal{M}_{\rm coal}^{(0)}|^2
    }.
\end{equation}
Here the squared virtual amplitude is neglected, as it contributes only beyond NLO.

After including the on-shell external-field contributions, the remaining UV divergence is proportional to the Born amplitude. We fix the counterterm for the LFV coupling by subtracting the remaining divergence in the $\overline{\rm MS}$ scheme.

Including the on-shell external-field contributions, we expand the result for $\lambda_{\rm IR}\ll m_e,m_\mu$, retaining the infrared logarithm and the finite terms. The relative virtual correction is then
\begin{equation}\label{eq:app_delta_v_explicit}
    \begin{aligned}
        \delta_{\rm v}\simeq{}&\frac{\alpha}{2\pi}\operatorname{Re}\Bigg\{ \frac{2}{(m_e-m_\mu)^2-s} \Bigg[ -m_e^4 C_0+2m_e^3m_\mu C_0-m_\mu^4 C_0+m_\mu^2\left( -1+B_0^{e\gamma}+B_0^{e\mu}+2sC_0 \right)\\
        &+m_e^2\left(-1+B_0^{\mu\gamma}+B_0^{e\mu} -2m_\mu^2 C_0+2sC_0 \right)+s\left( 1-B_0^{e\gamma}-B_0^{\mu\gamma}-sC_0 \right)\\
        &-m_em_\mu\left[ B_0^{e\gamma}+B_0^{\mu\gamma} +2\left(-1+B_0^{e\mu}-(m_\mu^2-s)C_0\right) \right] \Bigg]+\frac12\sum_{\ell=e,\mu} \left[ \ln\frac{m_\ell^2}{\mu_R^2} -4-4\ln\frac{\lambda_{\rm IR}}{m_\ell} \right] \Bigg\}, 
    \end{aligned}
\end{equation}
where $B_0$ and $C_0$ are the scalar two- and three-point integrals \cite{Denner:1991kt}, with the conventions specified below. For the photon--lepton functions $B_0^{e\gamma}$ and $B_0^{\mu\gamma}$, we retain the leading terms in their small-$\lambda_{\rm IR}$ expansion,
\begin{equation}
    \begin{aligned}
        B_0^{e\gamma}&=2+\ln\frac{\mu_R^2}{m_e^2},\\
        B_0^{\mu\gamma} &=2+\ln\frac{\mu_R^2}{m_\mu^2}.
    \end{aligned}
\end{equation}
For the electron--muon loop, the corresponding two-point function is
\begin{equation}
    B_0^{e\mu}=-\int_0^1\mathrm du\, \ln\frac{ um_e^2+(1-u)m_\mu^2-u(1-u)s-i0 }{\mu_R^2}.
\end{equation}
The scalar triangle integral in our convention is given by
\begin{equation}
    \begin{aligned}
        C_0 =\int_0^1\mathrm dx\int_0^{1-x}\mathrm dy\, \frac{1}{ xm_e^2+y\lambda_{\rm IR}^2+zm_\mu^2 -xym_e^2-yzm_\mu^2-xzs-i0 }, 
    \end{aligned}
\end{equation}
where $z=1-x-y$.

Separating the universal infrared logarithm from the finite
remainder, we obtain
\begin{equation}\label{eq:app_deltaV_ren}
    \delta_{\rm v} = \frac{\alpha}{\pi} \left[ B(\beta_{e\mu}) \ln\frac{\lambda_{\rm IR}}{\sqrt{s}} + C_{\rm v}^{\rm finite,\overline{\rm MS}} (s,m_e,m_\mu;\mu_R)\right].
\end{equation}
The coefficient of the infrared logarithm is the same function $B(\beta_{e\mu})$ that appears in the real-soft contribution. We use $\sqrt{s}$ as the reference scale in the virtual infrared logarithm $\ln(\lambda_{\rm IR}/\sqrt{s})$, following the convention adopted in Ref.~\cite{Nicrosini:1988hw}. A different reference scale would merely redefine the finite remainder without changing the complete virtual correction.
The scale $\mu_R$ is the $\overline{\rm MS}$ renormalization scale of the coupling $g_{ae\mu}(\mu_R)$. We can verify that
\begin{equation}
    \dfrac{\partial C_{\rm v}^{\rm finite,\overline{\rm MS}} (s,m_e,m_\mu;\mu_R)}{\partial \ln \mu_R^2}=\dfrac{3}{2}\,.
\end{equation}
Therefore, the finite virtual correction can be separated into its explicit scale-dependent part and a scale-independent remainder,
\begin{equation}\label{eq:app_Cvirt_muR}
    C_{\rm v}^{\rm finite,\overline{\rm MS}} (s,m_e,m_\mu;\mu_R) = \frac{3}{2} \ln\frac{\mu_R^2}{s} + \widehat C_{\rm v}^{\overline{\rm MS}} (s,m_e,m_\mu).
\end{equation}
The scale-independent function entering the numerical calculation is defined by 
\begin{align}\label{eq:app_Cvirt_definition}
    \widehat C_{\rm v}^{\overline{\rm MS}} (s,m_e,m_\mu) =  \lim_{\lambda_{\rm IR}\to0} \left[ \frac{\pi}{\alpha} \delta_{\rm v} - B(\beta_{e\mu}) \ln\frac{\lambda_{\rm IR}}{\sqrt{s}} - \frac{3}{2}\ln \frac{\mu_R^2}{s}\right]  .
\end{align}

\subsubsection{Infrared cancellation}

The virtual and real-soft corrections are separately dependent on the temporary photon mass, but their sum is finite. Combining Eqs.~\eqref{eq:app_deltaR_soft} and \eqref{eq:app_deltaV_ren}, the regulator-dependent logarithms satisfy
\begin{equation}\label{eq:app_IR_cancellation}
    B(\beta_{e\mu}) \ln\frac{\lambda_{\rm IR}}{\sqrt{s}} + B(\beta_{e\mu}) \ln\frac{2E_\gamma^{\rm th}}{\lambda_{\rm IR}} = -B(\beta_{e\mu}) \ln\frac{\sqrt{s}}{2E_\gamma^{\rm th}}.
\end{equation}
The fictitious photon mass therefore cancels exactly from the inclusive soft-plus-virtual correction.

Using Eq.~\eqref{eq:app_Cvirt_muR}, the finite result is
\begin{equation}\label{eq:app_deltaSV_final}
    \delta_{\rm sv} (s;\mu_R,E_\gamma^{\rm th}) = \delta_{\rm v} +\delta_{\rm s} = \frac{\alpha}{\pi} \bigg[ -B(\beta_{e\mu}) \ln\frac{\sqrt{s}}{2E_\gamma^{\rm th}} + \frac{3}{2} \ln\frac{\mu_R^2}{s}+ \widehat C_{\rm v}^{\overline{\rm MS}} (s,m_e,m_\mu) + C_{\rm s}^{\rm finite} (s,m_e,m_\mu)
\bigg]\,.
\end{equation}
The soft-plus-virtual correction entering the numerical calculation is evaluated at the coalescence point, where $s=m_a^2$. We adopt the central renormalization scale $\mu_R=\sqrt{s}=m_a$, 
which eliminates the
explicit scale-dependent logarithm in Eq.~\eqref{eq:app_deltaSV_final}.

As a sanity check, we compare our results with those in Ref.~\cite{Nicrosini:1988hw}.
Evaluating the real-soft integral in Eq.~\eqref{eq:app_real_soft_phase_space} for equal lepton masses $m_e = m_\mu = m$ 
and using the center-of-mass photon-energy cutoff $E_{\gamma,\rm min}$ of Ref.~\cite{Nicrosini:1988hw}, we obtain in the high energy limit,
\begin{equation}
    \delta_{\rm s}\simeq \frac{\alpha}{\pi}\left[ 2\left(\ln\frac{s}{m^2}-1\right) \ln\frac{2E_{\gamma,\min}}{\lambda_{\rm IR}} -\frac{1}{2}\ln^2\frac{s}{m^2} +\ln\frac{s}{m^2} -\frac{\pi^2}{3} \right].
\end{equation}
The constant term in brackets is $-\pi^2/3$, 
whereas Eq.~(A.3) of Ref.~\cite{Nicrosini:1988hw} 
gives $+\pi^2/3$. 
We find that 
the negative sign reproduces the $\pi^2$ term in their combined result, Eq.~(A.5), 
suggesting a possible typographical error. In the same limit, 
evaluating Eq.~{\eqref{eq:app_delta_v_explicit}} at $\mu_R=\sqrt{s}$ gives
\begin{equation}
    \delta_{\rm v} \simeq \frac{\alpha}{\pi}\left[ \left(\ln\frac{s}{m^2}-1\right) \ln\frac{\lambda_{\rm IR}^2}{s} 
    +\frac{1}{2}\ln^2\frac{s}{m^2} +\frac{1}{2}\ln\frac{s}{m^2} +\frac{2\pi^2}{3}+1 \right].
    \label{eq:deltav:check}
\end{equation}
Note that $\delta_{\rm v}$ in Eq.~\eqref{eq:deltav:check} agrees with the result in Eq.~(A.2) of Ref.~\cite{Nicrosini:1988hw} 
except for the last term, which is $+1$ in our result and $-2$ in Ref.~\cite{Nicrosini:1988hw}. 
This difference arises from the different interaction Lagrangians;
we have verified that the constant term $-2$ 
is recovered for a conserved vector current.

\begin{figure}[!htb]
    \centering
    \includegraphics[width=0.7\textwidth]{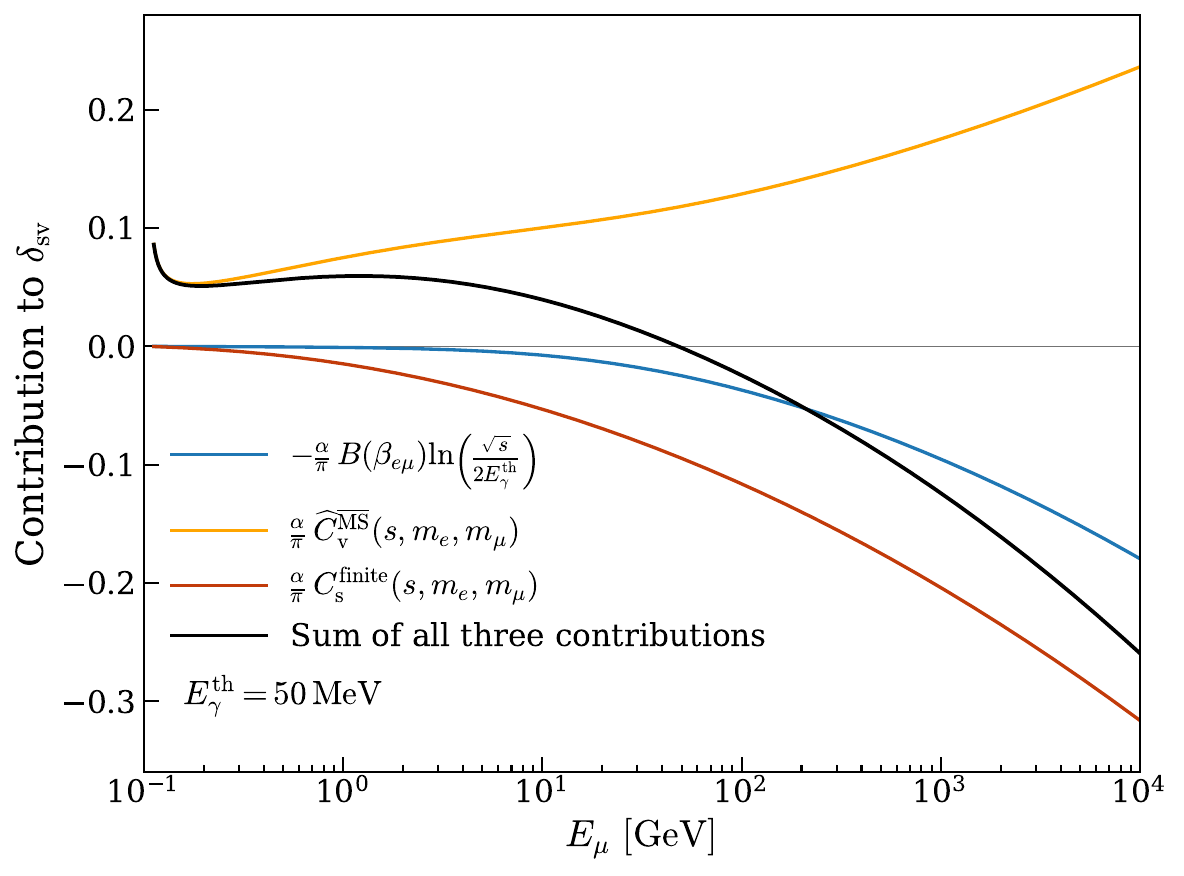}
    \caption{Individual contributions to the soft-plus-virtual correction $\delta_{\rm sv}$ in Eq.~\eqref{eq:app_deltaSV_final}for the ICARUS benchmark with $E_\gamma^{\rm th}=50~{\rm MeV}$. The correction is evaluated at the coalescence point with $\mu_R=\sqrt{s}$. The black curve is the sum of the three displayed contributions.}
    \label{fig:ICARUS_SV_term_comparison}
\end{figure}

Fig.~\ref{fig:ICARUS_SV_term_comparison} shows the remaining three contributions for the ICARUS photon reconstruction threshold $E_\gamma^{\rm th}=50~{\rm MeV}$. We find that the finite virtual contribution is positive, while the universal soft-logarithmic term and the finite real-soft term are negative. At sufficiently
high energies, the latter two terms together outweigh the positive finite virtual contribution. For the 
benchmark shown in Fig.~\ref{fig:ICARUS_SV_term_comparison}, the resulting soft-plus-virtual correction
crosses zero near $E_\mu=48\,\mathrm{GeV}$, corresponding to
$m_a\simeq245\,\mathrm{MeV}$.

The quantity $\sigma_{\rm sv}=\sigma_{\rm coal}^{(0)}\delta_{\rm sv}$
is a signed $\mathcal{O}(\alpha)$ correction to the Born coalescence
cross section. In particular, the virtual term enters through its
interference with the Born amplitude, as shown in Eq.~\eqref{eq:app_delta_v_interference}, and can
have either sign. The coalescence contribution in the soft
approximation is
$\sigma_{\rm coal}^{(0)}+\sigma_{\rm sv}=\sigma_{\rm coal}^{(0)}(1+\delta_{\rm sv})
$. The factor $1+\delta_{\rm sv}$ is positive throughout the range
shown in Fig.~\ref{fig:ICARUS_SV_term_comparison}. At $E_\mu\simeq10\,\mathrm{TeV}$, it is approximately $0.74$, corresponding to a $26\%$ reduction of the tree-level Born contribution.

\section{Atmospheric positive-muon flux}
\label{sec:app_muplus_flux}

\begin{figure}[!htb]
    \centering
    \includegraphics[width=0.72\textwidth]{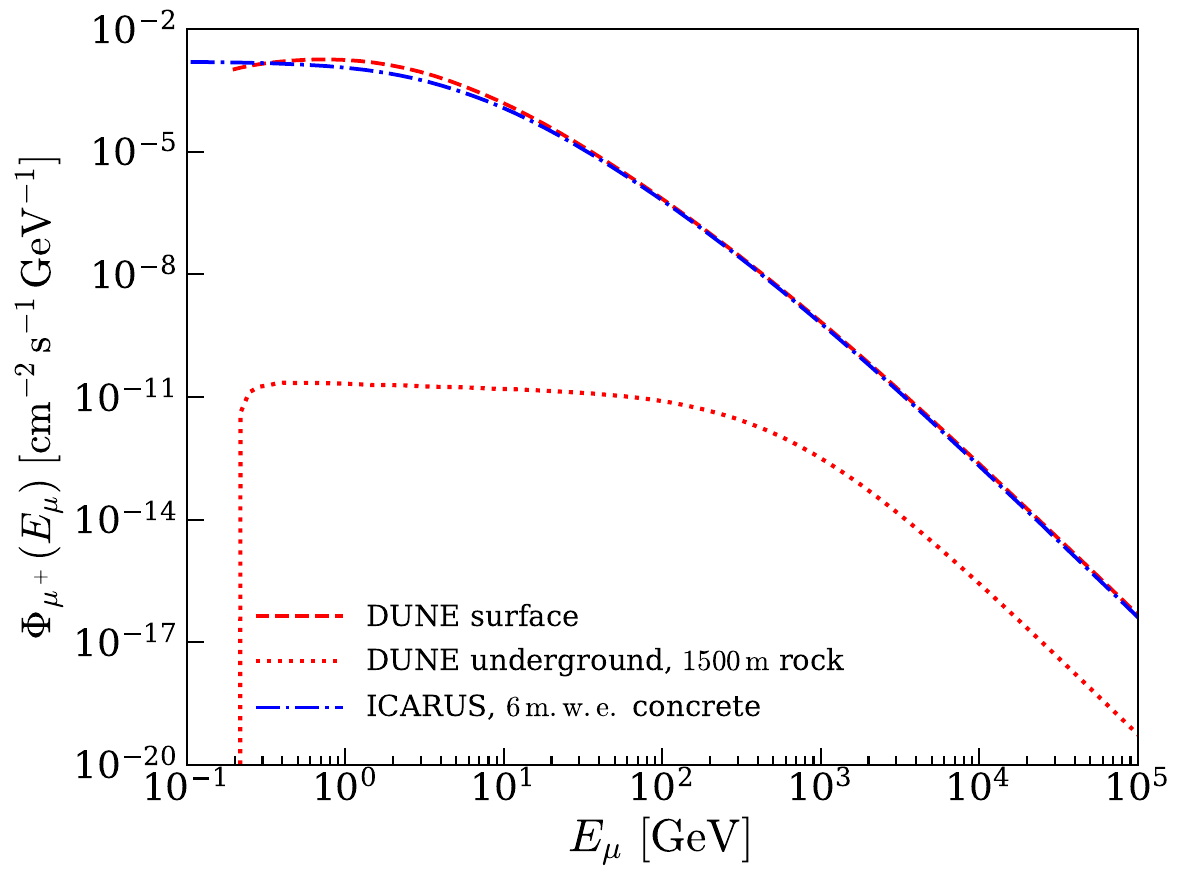}
    \caption{Angle-integrated differential atmospheric positive-muon fluxes used in the event-rate calculation. The ICARUS and DUNE surface inputs are site-specific, charge-resolved, angle-dependent spectra calculated with \texttt{MCEq}. For ICARUS, the surface spectrum is propagated through a $6~\mathrm{m.w.e.}$ concrete overburden before angular integration. The DUNE underground spectrum is obtained by propagating the DUNE-location surface flux through a representative depth of $1500~\mathrm{m}$ of standard rock using \texttt{MUTE v3}. Each spectrum is integrated over the angular domain covered by its corresponding angle-resolved input, with the underground DUNE range limited by the available \texttt{MUTE} slant-depth support.}
    \label{fig:muplus_flux_comparison}
\end{figure}

The production yields in Eq.~\eqref{eq:event_rate_general} depend directly on the incident atmospheric positive-muon spectrum. We generate charge-resolved, angle-dependent surface spectra at the ICARUS and DUNE locations using \texttt{MCEq}~\cite{Fedynitch:2015zbe}. The corresponding input quantity is written as
\begin{equation}\label{eq:app_angle_resolved_muon_flux}
    \phi_{\mu^+}^{(j)}(T_\mu,\mu) \equiv \frac{d^2\Phi_{\mu^+}^{(j)}} {dT_\mu\,d\Omega},
\end{equation}
where $\mu\equiv\cos\theta$,  $T_\mu$ is the muon kinetic energy and $j$ denotes the detector location or propagation configuration. Assuming azimuthal symmetry, the angle-integrated differential flux is
\begin{equation}\label{eq:angle_integrated_muon_flux_appendix}
    \Phi_{\mu^+}^{(j)}(E_\mu) = 2\pi \int_{\mu_{\min}^{(j)}}^{1} d\mu\, \phi_{\mu^+}^{(j)} \left(E_\mu-m_\mu,\mu\right).
\end{equation}
The conversion from kinetic to total energy is $E_\mu=T_\mu+m_\mu$. Since $dE_\mu=dT_\mu$, this change of variable introduces no additional Jacobian. In the numerical calculation, the angular dependence at fixed energy is obtained by linearly interpolating between the zenith-angle nodes supplied in the input spectra.

For the DUNE-size surface benchmark, the \texttt{MCEq} spectrum covers $0\leq\mu\leq1$ and is integrated directly. The underground DUNE spectrum is obtained by propagating the DUNE-location surface flux through a representative depth of $1500~\mathrm{m}$ of standard rock using \texttt{MUTE v3}~\cite{Woodley:2024eln}. Its available angle-resolved spectrum extends down to $\mu_{\min}^{\mathrm{DUNE,und}}\simeq0.285$, as determined by the maximum slant depth supported in the propagation calculation. We therefore perform the angular integral only over the supplied range and do not extrapolate the underground spectrum toward the horizontal direction.

The ICARUS detector is covered by three approximately $1~\mathrm{m}$ concrete layers, corresponding to a total overburden of $6~\mathrm{m.w.e.}$~\cite{ICARUS:2025rdw}. We model this overburden as a flat and uniform slab with vertical column depth
\begin{equation}\label{eq:app_icarus_vertical_column_depth}
    X_0 = 6~\mathrm{m.w.e.} = 600~\mathrm{g\,cm^{-2}}.
\end{equation}
A muon with zenith-direction cosine $\mu$ traverses the slant column depth
\begin{equation}\label{eq:app_icarus_slant_column_depth}
    X(\mu) = \frac{X_0}{\mu}.
\end{equation}

We describe the average muon energy loss using the continuous-slowing-down approximation with energy independent stopping-power coefficients, following Refs.~\cite{Bulmahn:2009ub,ParticleDataGroup:2018ovx},
\begin{equation}\label{eq:app_muon_energy_loss_concrete}
    -\frac{dT_\mu}{dX} = a_{\mathrm{c}} + b_{\mathrm{c}}T_\mu\,.
\end{equation}
For shielding concrete, we adopt the material parameters tabulated by the Particle Data Group~\cite{PDG:ShieldingConcrete2022}
\begin{equation}\label{eq:app_concrete_energy_loss_parameters}
    a_{\mathrm{c}} = 1.711\times10^{-3} ~\mathrm{GeV\,cm^2\,g^{-1}}, \qquad
    E_{\mathrm{crit}}^{\mathrm{c}} = 700~\mathrm{GeV}, \qquad
    b_{\mathrm{c}} = \frac{a_{\mathrm{c}}} {E_{\mathrm{crit}}^{\mathrm{c}}} = 2.44\times10^{-6} ~\mathrm{cm^2\,g^{-1}}.
\end{equation}
Here $E_{\mathrm{crit}}^{\mathrm{c}}$ is the approximate muon critical energy at which the ionization and radiative contributions are equal.

For constant $a_{\mathrm{c}}$ and $b_{\mathrm{c}}$, the surface kinetic energy $T_{\mu,i}$ required to obtain a final kinetic energy $T_{\mu,f}$ after crossing the overburden is
\begin{equation}\label{eq:app_muon_initial_final_energy_mapping}
    T_{\mu,i} = \left( T_{\mu,f} + \epsilon_{\mathrm{c}} \right) \exp\left[ b_{\mathrm{c}}X(\mu) \right] - \epsilon_{\mathrm{c}}, \qquad \epsilon_{\mathrm{c}} \equiv \frac{a_{\mathrm{c}}}{b_{\mathrm{c}}} = E_{\mathrm{crit}}^{\mathrm{c}}.
\end{equation}
The associated energy Jacobian is
\begin{equation}\label{eq:app_muon_transport_jacobian}
    \frac{dT_{\mu,i}}{dT_{\mu,f}} = \exp\left[ b_{\mathrm{c}}X(\mu) \right].
\end{equation}
Conservation of the differential number of muons then gives
\begin{equation}\label{eq:app_icarus_flux_transport}
    \phi_{\mu^+}^{\mathrm{ICARUS,OB}}(T_{\mu,f},\mu) = \phi_{\mu^+}^{\mathrm{ICARUS,surf}} (T_{\mu,i},\mu) \exp\left[ b_{\mathrm{c}}X(\mu) \right].
\end{equation}
The exactly horizontal endpoint, $\mu=0$, corresponds to an infinite slant depth in the flat-slab approximation and is assigned zero transmitted flux. This single endpoint has zero measure in the angular integral.

The ICARUS flux used in the event-rate calculation is therefore
\begin{equation}\label{eq:app_icarus_angle_integrated_flux_after_overburden}
    \Phi_{\mu^+}^{\mathrm{ICARUS}}(E_\mu) = 2\pi \int_0^1 d\mu\, \phi_{\mu^+}^{\mathrm{ICARUS,OB}} \left(E_\mu-m_\mu,\mu\right).
\end{equation}
The energy interpolation of the surface spectrum is performed separately at each angular node before applying Eq.~(\ref{eq:app_muon_initial_final_energy_mapping}); the propagated values are subsequently interpolated in $\mu$ and integrated.

The constant-coefficient treatment in Eq.~(\ref{eq:app_muon_energy_loss_concrete}) is intended as a phenomenological continuous-loss approximation. It neglects the energy dependence of the stopping-power coefficients, stochastic radiative losses, range straggling, secondary-particle production, and the detailed ICARUS building geometry.

Fig.~\ref{fig:muplus_flux_comparison} compares the three angle-integrated positive-muon fluxes used in the event-rate calculation. The ICARUS curve includes the $6~\mathrm{m.w.e.}$ concrete propagation described above, while the DUNE underground curve includes propagation through $1500~\mathrm{m}$ of standard rock using \texttt{MUTE v3}. The much larger underground column depth produces a correspondingly stronger suppression of the DUNE spectrum.

\clearpage
\twocolumngrid

\bibliography{flavoraxion}

%%%%%%%%%%%%%%%%%%%%%%%%%%%%%%%%%%%%%%%%%%%%%%%%%%%%%%%%
\end{document}